\documentclass[twocolumn,a4paper,nofootinbib]{revtex4-1}
\usepackage{amsmath,amssymb,amsfonts}
\usepackage{graphicx}
\usepackage{xcolor}
\usepackage{braket}
\usepackage{physics}
\usepackage{bm}
\usepackage{tikz}
\usetikzlibrary{positioning,calc}
\usepackage{hyperref}
\usepackage{url}
\hypersetup{pdftitle={Low-entanglement tensor-network reservoir computing with memory provided by width}, pdfauthor={Ryo Sakai, Kohei Suzuki}}

\begin{document}

\title{Low-entanglement tensor-network reservoir computing \\ with memory provided by width}

\author{Ryo Sakai}
\email{r.sakai@j-ij.com}
\affiliation{JIJ Inc., 3-3-6 Shibaura, Minato-ku, Tokyo, 108-0023, Japan}

\author{Kohei Suzuki}
\email{k.suzuki@j-ij.com}
\affiliation{JIJ Inc., 3-3-6 Shibaura, Minato-ku, Tokyo, 108-0023, Japan}

\begin{abstract}
  We treat the simulation of a quantum reservoir by matrix product density operators at small bond dimension $\chi$ as a reservoir in its own right, not as an approximation of the original quantum reservoir, and call it the tensor-network reservoir computer (TNRC).
  The quantum reservoir is an Ising chain that receives the input at one end.
  With the standard truncation of the singular values, which follows the singular value decomposition after each two-site gate, the TNRC with $\chi \geq 2$ is chaotic in all our tests and thus does not forget its initial condition;
  \textit{i.e.} it lacks the echo-state property that a reservoir requires.
  We introduce a tapered truncation, which damps the kept singular values that are close to the largest discarded one, and find that, with a suitable taper exponent, it restores the echo-state property for chains of up to 64 qubits.
  At a fixed number of features, the memory capacity of the TNRC grows with the width of the chain, its number of qubits, as that of a delay line grows with its length.
  At 64 qubits, it exceeds that of an echo state network with as many nodes as the TNRC has features.
  Meanwhile, the state remains nearly pure, and the entanglement across each bond, which cannot exceed $\log\chi$, stays far below this bound.
  Together, these results indicate that the memory is provided by the width of the chain and requires little entanglement.
  The bond dimension still matters: both the memory capacity and the information processing capacity grow with $\chi$, although the latter remains below that of the echo state network.
  We further use the TNRC as a frozen, \textit{i.e.} untrained, encoder for multistep forecasting of coupled Lorenz-63 oscillators, and find that the memory of the encoder can improve the forecast when the bond dimension is larger than one.
  On the METR-LA traffic data, no frozen encoder clearly improves on a linear readout of the raw inputs.
\end{abstract}

\maketitle

\section{Introduction}
\label{sec:introduction}

Reservoir computing processes time series with a fixed dynamical system, the reservoir, whose state is mapped to the output by a trained linear readout~\cite{Jaeger:2001esn,Lukosevicius:2009rc}.
Since only the readout is trained, any physical system with rich enough input-driven dynamics can serve as the reservoir~\cite{Tanaka:2019ueh},
provided that it has the echo-state property:
its state forgets the initial condition and becomes a function of the input history~\cite{Jaeger:2001esn,Yildiz:2012esp,Kobayashi:2024kwz}.
Quantum reservoir computing (QRC) uses a driven quantum many-body system as the reservoir and reads out expectation values of local observables~\cite{Fujii:2016zzz,Nakajima:2018vvn,Fujii:2020vdl,Mujal:2021crg,Ghosh:2021bwc,Tariq:2026asy}.
The input is typically written into one or a few qubits by a reset~\cite{Fujii:2016zzz,Sannia:2022keb}.
The echo-state property and the fading memory, \textit{i.e.} the decay of the influence of an input with its age, come from the dissipation caused by such a reset,
by measurements followed by resets~\cite{Hu:2023moy,Morgui-Sancho:2026glt},
by a probabilistic reset of all qubits~\cite{Chen:2020iry},
or by losses on all qubits~\cite{Kubota:2023cpu,Sannia:2022keb}.
To obtain more features from the same reservoir, the observables are often read out at several times between two inputs, and these times are called virtual nodes~\cite{Appeltant:2011vn,Fujii:2016zzz,Nakajima:2018vvn};
we follow this practice in this paper.
How the performance relates to the dynamical regime of the reservoir and to the quantum properties of its state has been studied from several angles~\cite{Martinez-Pena:2021qar,Gotting:2023iye,Cindrak:2026hro,Domingo:2026ewg}.

A quantum reservoir is usually designed by classical simulation, and the density matrix of an open system of $N_{\mathrm{q}}$ qubits has $4^{N_{\mathrm{q}}}$ entries.
For a chain whose state has weak correlations across each cut, matrix product representations, a kind of tensor network, reduce this cost.
A pure state is written as a matrix product state (MPS), and a mixed state as a matrix product operator (MPO)~\cite{Zwolak:2004nwu} or, with positivity guaranteed by construction, as a matrix product density operator (MPDO)~\cite{Verstraete:2004gdw}, also known as a locally purified density operator~\cite{Werner:2015yxz,Guo:2023dqn}.
The cost and the accuracy of these representations are set by the bond dimension $\chi$, the number of singular values that are kept when the state is split at a bond between two neighboring sites (qubits).
The MPO and the MPDO have been used to simulate noisy quantum circuits~\cite{Noh:2020xbq,2021PhRvR...3b3005C,Guo:2023dqn}, and the MPDO also to learn the noise of quantum hardware by automatic differentiation~\cite{Sakai:2026eon}.
Tensor networks themselves have also been used as reservoirs~\cite{Sato_2025,Sasaki:2026xyb} or as models of time series~\cite{martinez2025tensor}.
An MPS simulation of a quantum extreme learning machine, a quantum reservoir without memory, whose features depend only on the current input, classified images as accurately at small bond dimensions as at large ones~\cite{Solanki:2025xji}.
When a quantum reservoir with memory is simulated at a bond dimension that is small enough to be cheap, however, the truncation of the singular values, which follows each two-site gate of the simulated time evolution, changes the dynamics.
A related case is the time-dependent variational principle (TDVP), which projects the time evolution onto MPSs of a fixed bond dimension and thereby makes the dynamics nonlinear.
For thermalizing systems at small bond dimension, the projected dynamics is chaotic~\cite{Leviatan:2017vur,Hallam:2018mmi},
and a chaotic reservoir has no echo-state property.
To our knowledge, no previous work has studied what such a simulation does as a reservoir with memory:
whether it has the echo-state property, how its memory scales with the number of qubits, and what its bond dimension controls.

In this work, we treat the MPDO simulation of a quantum reservoir at small bond dimension itself as a reservoir, which we call the tensor-network reservoir computer (TNRC).
Note that Sato \textit{et al.}~\cite{Sato_2025} use the same name for a reservoir made of random tensor networks.
The quantum reservoir is a nearest-neighbor Ising chain in a tilted field, which has both a transverse and a longitudinal component, driven through a reset channel at one end.
With the standard (hard) truncation of the singular values, the TNRC turns out to be chaotic at all tested $\chi \geq 2$ and thus has no echo-state property.
We therefore replace the hard truncation by a tapered one, which damps the kept singular values that are close to the largest discarded one.
An exponent sets how far this damping reaches into the larger singular values.
With an exponent chosen by an echo-state test, the taper gives the TNRC the echo-state property at all tested $\chi \geq 2$ for chains of up to 64 qubits.

We compare the TNRC for chains of up to 64 qubits with two references.
One is the density-matrix simulation of the same quantum reservoir without any truncation, which is feasible up to 8 qubits and which we call the full QRC.
The other is an echo state network (ESN)~\cite{Jaeger:2001esn}, a random recurrent network of $\tanh$ nodes, with as many nodes as the TNRC and the full QRC have features.
We use three benchmarks.
The memory capacity~\cite{Jaeger_2001} measures how many past inputs a linear readout can recover from the reservoir,
and the information processing capacity (IPC)~\cite{dambre2012information} extends this measure to polynomials of the past inputs.
In the nonlinear autoregressive moving-average (NARMA) tasks~\cite{846741,Jaeger:2002sysid,Kobayashi:2024kwz}, the readout has to follow a nonlinear recurrence driven by the input.
We then use the TNRC with several inputs at once in the spatiotemporal information conversion machine (STICM)~\cite{Peng:2024sticm} for multistep forecasting.
The data are a system of 30 coupled Lorenz-63 oscillators~\cite{chen2020autoreservoir}, which we call cells, and the METR-LA traffic data~\cite{Li:2018dcrnn}, which are the speeds of vehicles recorded by detectors on the freeways of Los Angeles.
The STICM forecasts one target variable from a window of past observations of many variables.
For each time of the window, its encoder maps the observations up to this time to a delay embedding~\cite{Takens:1981} of the target, a vector that holds the value of the target at this time and at the times that follow it.
For the latest times of the window, the times that follow lie in the future.
The forecast of the target at a future time is the average of the entries of these vectors that refer to that time.
We replace the trained encoder by a reservoir that is frozen, \textit{i.e.} not trained, followed by a trained linear readout.
Earlier predictors based on delay embeddings also use frozen random networks~\cite{chen2020autoreservoir,Yang:2024irp}.

We call the number of qubits the width of the reservoir.
Our main result is that the memory of the TNRC is provided by its width.
With the number of features held fixed by reading wider chains at fewer virtual nodes, the memory capacity grows with the width.
At $N_{\mathrm{q}} = 64$ and $\chi = 4$, the farther a site is from the input site, the older is the input that a readout restricted to this site recovers best.
The chain thus resembles a delay line, a chain of elements each of which holds the input one step older than the one before it.
It is, however, not a simple delay line:
more than half of its memory capacity comes from inputs so old that a readout restricted to any single site recovers almost nothing of them.
At $N_{\mathrm{q}} = 64$, the memory capacity exceeds that of the ESN at both $\chi = 2$ and 4.
We do not regard this as an advantage over classical reservoirs, since a delay line, or an ESN tuned for memory~\cite{Jaeger_2001}, can have as large a memory capacity, and the ESN we use has the larger IPC.
The point is rather that this memory requires little entanglement.
We measure it by the entanglement of formation~\cite{Bennett:1996gf} across a bond, a measure of the entanglement of mixed states that reduces to the entanglement entropy for pure states.
In the TNRC, we can bound it because the reset at the input end is the only operation that makes the state mixed.
The MPDO, which stores a mixed state as a pure state of the chain and an auxiliary system, then needs the auxiliary system only at the input site.
Since this site is at the end of the chain, the singular values at each bond give the entropy of the block of sites on the side of the bond away from the input,
and this entropy, which is at most $\log\chi$, bounds the entanglement of formation across the bond from above, as we show in sec.~\ref{sec:tnrc}.
For $N_{\mathrm{q}} \geq 4$ and $\chi = 2$ and 4, its time average turns out to be far smaller: it stays below a fifth of $\log\chi$ at every bond.
The state as a whole is also nearly pure, whereas that of the full QRC is strongly mixed.
The bond dimension nevertheless affects the reservoir.
At fixed width $N_{\mathrm{q}} \geq 4$, both capacities grow with $\chi$ up to the largest tested value.
Moreover, at $\chi = 1$, where the state is a product state, chains of $N_{\mathrm{q}} \geq 16$ lose the echo-state property.

In the STICM, we examine what the memory and the bond dimension of a frozen TNRC encoder contribute to a forecast.
Each input variable is written into its own site by a reset of adjustable weight.
A full reset erases the previous state of the site, and since every site receives an input, it leaves the encoder without memory.
A partial reset keeps part of the previous state, and the weaker the reset, the longer is the memory of the encoder.
We consider two cases for the Lorenz system.
In the first, the inputs of the encoder are a subset of the variables, selected for each target, which includes all three variables of the cell of the target.
The current inputs then nearly determine the forecast, and the memory does not improve it.
In the second, only one variable of each cell is observed, and the other two have to be inferred from past observations.
Here the memory improves the forecast of the linear readout at $\chi = 2$ and 4 but not at $\chi = 1$.
The bond dimension thus matters more the longer the memory of the encoder is.
Simple classical models of the same inputs are nevertheless more accurate in both cases than the TNRC encoders.
These are models of two kinds: random nonlinear features, each of which depends on only one to three of the input variables, and a polynomial of the target variable at a few delays.
On the METR-LA data, where the target is the speed at one detector, we compare the encoders with a linear readout that is applied to the raw inputs without any encoder.
The encoders improve on this readout only slightly, if at all.
No encoder correlates with the observed speeds better than this readout beyond the statistical uncertainty of the evaluation.
Beyond this uncertainty, a few encoders have a smaller root-mean-square error, by less than 10\%, and only the trained encoder of the STICM correlates better with the deviations of the speeds from the daily cycle.

We emphasize that these results are limited in three respects.
First, the single-input TNRC is not an approximation of the full QRC.
At the largest widths at which we can compare the two, their features differ by several times the variation of the features of the full QRC over time, at each bond dimension $\chi \geq 2$ that we tested.
Moreover, the truncation, tapered or not, is a nonlinear map of the state, so the TNRC is a classical dynamical system that cannot be realized as a quantum channel.
Second, the ESN has a larger IPC and smaller NARMA errors than the TNRC,
and in the STICM on the Lorenz system, classical random features of the same inputs are more accurate than the TNRC.
Third, the exponent of the taper is a free parameter, which we fixed by the echo-state test.
Within these limits, the aim of the current study is to characterize how a cheap tensor-network simulation of a quantum reservoir behaves as a reservoir, and in particular how its memory depends on the width and on the bond dimension.

The remainder of this paper is organized as follows.
Section~\ref{sec:method} introduces the quantum reservoir, its MPDO simulation with the tapered truncation, the ESN, and the benchmarks.
Section~\ref{sec:results} presents the echo-state test, the capacities, and the diagnostics of the state for a single input.
Section~\ref{sec:sticm} applies the reservoirs to multivariate forecasting with the STICM.
Section~\ref{sec:discussion} summarizes the results, discusses what the bond dimension controls, and gives future directions.

\section{Method}
\label{sec:method}

\subsection{Quantum reservoir}
\label{sec:qrc}

The reservoir is a chain of $N_{\mathrm{q}}$ qubits with the Hamiltonian
\begin{align}
  H = J \sum_{i=0}^{N_{\mathrm{q}}-2} X_i X_{i+1} + h_z \sum_{i=0}^{N_{\mathrm{q}}-1} Z_i + h_x \sum_{i=0}^{N_{\mathrm{q}}-1} X_i,
  \label{eq:hamiltonian}
\end{align}
where $X_i$ and $Z_i$ are the Pauli operators on site $i$, $J$ is the coupling, and $h_z$ and $h_x$ are the transverse and longitudinal fields.
We set $J = 1$, $h_z = 1$, and $h_x = 0.5$ throughout this paper.
The longitudinal field makes the chain non-integrable.
An input $x_t$ at step $t$ is written into site 0 by the reset channel
\begin{align}
  \mathcal{E}_{x}(\rho) = \dyad{\psi(x)}_0 \otimes \mathrm{Tr}_0\, \rho,
  \label{eq:encoding}
\end{align}
where $\ket{\psi(x)} = \cos(\theta/2) \ket{0} + \sin(\theta/2) \ket{1}$ with the angle $\theta = (\pi/2) (1 + \tanh x)$.
The channel can be written as $\mathcal{E}_{x}(\rho) = \sum_{k} K_k \rho K_k^\dagger$ with the two Kraus operators $K_0 = \ket{\psi(x)}\!\bra{0}$ and $K_1 = \ket{\psi(x)}\!\bra{1}$ on site 0.

After this encoding of the input, the chain evolves under $H$ for a time $\tau$ until the next input.
The evolution is split into $V$ intervals of length $\tau / V$,
and after each interval the expectation values $\expval{Z_i}$ and $\expval{Z_i Z_j}$ ($1 \leq j - i \leq 4$) are recorded.
The $V$ times of these recordings are the virtual nodes~\cite{Fujii:2016zzz,Nakajima:2018vvn}, which give $V n_{\mathrm{obs}}$ features per input, where $n_{\mathrm{obs}} = \sum_{m=0}^{4} \max(N_{\mathrm{q}} - m, 0)$ is the number of observables.
We fix the feature budget at 630 and set $V = \lfloor 630 / n_{\mathrm{obs}} \rfloor$, so a wider chain has fewer virtual nodes, as listed in table~\ref{tab:operating_point}.
All reservoirs then have 600--630 features, so an effect of the width cannot come from more features.

The evolution time is $\tau = 8/J$.
The evolution is computed by first-order Trotter steps of length $\delta t \leq 0.1/J$.
Each step applies the single-site rotations generated by $h_z Z_i$ and $h_x X_i$, followed by the two-site gates, which are the rotations generated by $J X_i X_{i+1}$, on one bond after another from the input end of the chain to the far end.
The order of the bonds matters only for the TNRC of sec.~\ref{sec:tnrc}, where a truncation follows each two-site gate.
The number of Trotter steps per input is the smallest multiple of $V$ that is at least 80, so that each of the $V$ intervals holds a whole number of steps.
The chain starts in $\ket{0}^{\otimes N_{\mathrm{q}}}$.
The full QRC is the density-matrix simulation of this protocol, which we run with Qulacs~\cite{Suzuki2021qulacsfast} up to $N_{\mathrm{q}} = 8$.
All features are expectation values, without the sampling noise of measurements.

\begin{table}[t]
  \caption{
    Operating point of the single-input benchmarks.
    The columns give, for each number of qubits $N_{\mathrm{q}}$, the number of observables $n_{\mathrm{obs}}$, the number of virtual nodes $V$, the feature dimension $V n_{\mathrm{obs}}$, and the number of Trotter steps per input with their length $J \delta t$, which add up to the evolution time $\tau = 8/J$.
  }
  \label{tab:operating_point}
  \begin{tabular}{rrrrrr}
    \hline\hline
    $N_{\mathrm{q}}$ & $n_{\mathrm{obs}}$ & $V$ & Features & Steps & $J \delta t$ \\
    \hline
    2  & 3   & 210 & 630 & 210 & 0.038 \\
    4  & 10  & 63  & 630 & 126 & 0.063 \\
    6  & 20  & 31  & 620 & 93  & 0.086 \\
    8  & 30  & 21  & 630 & 84  & 0.095 \\
    16 & 70  & 9   & 630 & 81  & 0.099 \\
    32 & 150 & 4   & 600 & 80  & 0.100 \\
    64 & 310 & 2   & 620 & 80  & 0.100 \\
    \hline\hline
  \end{tabular}
\end{table}

\subsection{Tensor-network reservoir}
\label{sec:tnrc}

The TNRC runs the same protocol on an MPDO~\cite{Verstraete:2004gdw,Werner:2015yxz}.
For each site $i$, the MPDO tensor $A^{[i]}_{\alpha_{i-1}, \sigma_i, a_i, \alpha_i}$ has two bond indices $\alpha_{i-1}$ and $\alpha_i$ of dimension $\chi$ (the bond dimension), the physical index $\sigma_i$, and the inner index $a_i$ of dimension $\kappa$ (the inner dimension).
The outer bond indices of the two end sites, $\alpha_{-1}$ and $\alpha_{N_{\mathrm{q}}-1}$, have dimension one.
The inner index is also called the Kraus index~\cite{Werner:2015yxz,Guo:2023dqn}.
The tensors define the vector
\begin{align}
  \begin{split}
    \ket{\Psi} = \sum_{\{\sigma_i\}, \{a_i\}, \{\alpha_i\}} & \Bigl( \prod_i A^{[i]}_{\alpha_{i-1}, \sigma_i, a_i, \alpha_i} \Bigr) \\
                                                            & \times \ket{\sigma_0 \cdots \sigma_{N_{\mathrm{q}}-1}} \otimes \ket{a_0 \cdots a_{N_{\mathrm{q}}-1}},
  \end{split}
  \label{eq:purification}
\end{align}
a pure state of the chain and of an auxiliary system spanned by the inner indices.
The density matrix of the chain is its partial trace over the inner indices,
\begin{align}
  \rho = \mathrm{Tr}_{a_0, \ldots, a_{N_{\mathrm{q}}-1}} \dyad{\Psi}.
  \label{eq:mpdo}
\end{align}
A pure state of a larger system whose partial trace is $\rho$ is called a purification of $\rho$.
The MPDO thus stores a purification of $\rho$ in which the auxiliary system is attached site by site, and $\rho$ is positive by construction.

A two-site gate on the sites $i$ and $i+1$ is applied by merging the two tensors and applying the gate to the physical indices.
The result is split by a singular value decomposition (SVD) between the indices of site $i$ ($\alpha_{i-1}$, $\sigma_i$, and $a_i$) and those of site $i+1$, so the inner index of each of the two sites stays on its own site.
The split keeps the $\chi$ largest singular values~\cite{Vidal:2003pmm,Vidal:2003lvx}.
The gates are applied with the orthogonality center of the MPDO on the two sites.
This means that the tensors to the left of the two sites, taken together, map the values of the index $\alpha_{i-1}$ to orthonormal states of the sites on the left, with their inner indices included, and likewise for $\alpha_{i+1}$ and the sites on the right.
The SVD of the merged tensor is then the Schmidt decomposition of $\ket{\Psi}$ between the sites $0, \ldots, i$ and the sites $i+1, \ldots, N_{\mathrm{q}}-1$, with the inner indices included, and the singular values are its Schmidt coefficients across the bond.
After the split, the orthogonality center is moved to the sites of the next gate.
A channel with Kraus operators $\{K_k\}$ on site $i$ is applied, with the orthogonality center on this site, by stacking the tensors $K_k A^{[i]}$ along the inner index, which multiplies the dimension of this index by the number of Kraus operators.
The index is then truncated back to $\kappa$ by an SVD between it and the other three indices of the tensor~\cite{Werner:2015yxz,2021PhRvR...3b3005C,Guo:2023dqn}.
We set $\kappa = 2\chi$ throughout this paper, following ref.~\cite{2021PhRvR...3b3005C}.
As we show below, this choice matters only when several sites receive inputs, as in sec.~\ref{sec:sticm}.
The TNRC runs in single-precision complex arithmetic, and its features are divided by $\mathrm{Tr}\, \rho$, which the truncations lower slightly below one.

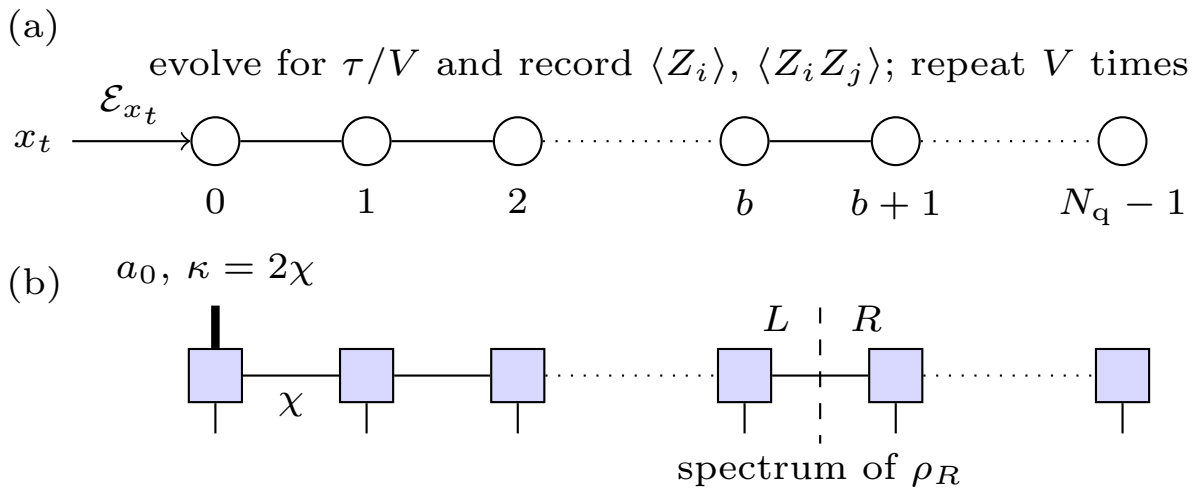
\begin{figure}[t]
  \centering
  \begin{tikzpicture}[
    site/.style={circle, draw, fill=white, minimum size=9pt, inner sep=0pt},
    tensor/.style={draw, fill=blue!15, minimum size=10pt, inner sep=0pt},
    lbl/.style={font=\scriptsize},
    ]
    \def\xs{{0, 1.0, 2.0, 3.5, 4.5, 6.0}}
    \node[lbl, anchor=west] at (-1.5, 0.75) {(a)};
    \foreach \i/\x/\t in {0/0/0, 1/1.0/1, 2/2.0/2, 3/3.5/b, 4/4.5/{b+1}, 5/6.0/{N_{\mathrm{q}}-1}} {
      \node[site] (q\i) at (\x, 0) {};
      \node[lbl, below=1pt of q\i] {$\t$};
    }
    \draw (q0) -- (q1) -- (q2);
    \draw[dotted] (q2) -- (q3);
    \draw (q3) -- (q4);
    \draw[dotted] (q4) -- (q5);
    \node[lbl] (in) at (-1.2, 0) {$x_t$};
    \draw[->] (in) -- node[above, lbl] {$\mathcal{E}_{x_t}$} (q0);
    \node[lbl, anchor=south] at (3.0, 0.25) {evolve for $\tau/V$ and record $\expval{Z_i}$, $\expval{Z_i Z_j}$; repeat $V$ times};
    \node[lbl, anchor=west] at (-1.5, -0.95) {(b)};
    \foreach \i/\x in {0/0, 1/1.0, 2/2.0, 3/3.5, 4/4.5, 5/6.0} {
      \node[tensor] (A\i) at (\x, -1.55) {};
      \draw (A\i.south) -- ++(0, -0.2);
    }
    \draw (A0) -- node[below, lbl] {$\chi$} (A1) -- (A2);
    \draw[dotted] (A2) -- (A3);
    \draw (A3) -- (A4);
    \draw[dotted] (A4) -- (A5);
    \draw[line width=1.6pt] (A0.north) -- ++(0, 0.28) node[above, lbl] {$a_0$, $\kappa = 2\chi$};
    \coordinate (cut) at ($(A3)!0.5!(A4)$);
    \draw[dashed] ($(cut) + (0, 0.45)$) -- ($(cut) + (0, -0.45)$);
    \node[lbl, anchor=east] at ($(cut) + (-0.08, 0.38)$) {$L$};
    \node[lbl, anchor=west] at ($(cut) + (0.08, 0.38)$) {$R$};
    \node[lbl] at ($(cut) + (0, -0.62)$) {spectrum of $\rho_R$};
  \end{tikzpicture}
  \caption{
    Schematic of the TNRC.
    (a) Single-input protocol on a chain of $N_{\mathrm{q}}$ qubits (circles).
    The input $x_t$ resets site 0 by the channel $\mathcal{E}_{x_t}$ of eq.~\eqref{eq:encoding},
    after which the chain evolves for $\tau/V$ and the observables $\expval{Z_i}$ and $\expval{Z_i Z_j}$ ($1 \leq j - i \leq 4$) are recorded, $V$ times per input.
    (b) MPDO of the TNRC.
    Each tensor (square) has a physical index (lower leg), and only the inner index of site 0 (thick upper leg) holds more than one value; the inner indices of the other sites are not drawn.
    The cut at the bond between sites $b$ and $b+1$ (vertical dashed line) then separates the right block $R$ from the left block $L$ and the inner index,
    so the squared Schmidt coefficients of the purification across this bond are the eigenvalues of the reduced density matrix $\rho_R$.
  }
  \label{fig:schematic}
\end{figure}

In the single-input protocol, the reset of site 0 is the only channel, so the inner index of site 0 is the only one in use, \textit{i.e.} the only one that ever holds more than one value.
We call such a purification one-sided.
Figure~\ref{fig:schematic} illustrates the protocol and this structure.
The one-sided purification has two consequences.

First, the inner dimension $\kappa$ plays no role in the single-input reservoir for any $\kappa \geq \chi$, since the inner truncation then discards nothing.
To see this, note that the SVD of the inner truncation is the Schmidt decomposition of $\ket{\Psi}$ between the chain and the inner index of site 0, and the Schmidt rank of this decomposition equals the rank of $\rho$.
This rank is at most $\chi$ right after a reset: site 0 is then in the pure state $\ket{\psi(x)}$ and thus uncorrelated with the rest of the system, so its tensor connects the inner index to the rest of the chain only through the bond index $\alpha_0$ of dimension $\chi$.
Until the next reset, the rank cannot grow, because the gates and the bond truncations act on the chain alone, and an operator on the chain cannot raise the Schmidt rank between the chain and the inner index.
For the bond truncations, including the modified one introduced below, this can be seen as follows.
A truncation at the bond between the sites $i$ and $i+1$ rescales or discards Schmidt vectors of the sites $i+1, \ldots, N_{\mathrm{q}}-1$.
The inner indices of these sites hold only one value, so these vectors are states of the chain alone, and the truncation is an operator on these sites.
An inner index of any dimension $\kappa \geq \chi$ therefore holds the purification without loss.

Second, the bond dimension limits the entropy of the part of the chain beyond each bond.
The bond between sites $b$ and $b+1$ divides the chain into the left block $L = \{0, \ldots, b\}$ and the right block $R = \{b+1, \ldots, N_{\mathrm{q}}-1\}$, as shown in fig.~\ref{fig:schematic}(b).
The only inner index in use, that of site 0, lies on the left of this bond, so the part of the system on the right of the bond is the block $R$ alone, without any auxiliary system.
The Schmidt decomposition of $\ket{\Psi}$ across the bond is then one between $R$ and the rest of the system, and its squared Schmidt coefficients are the eigenvalues of the reduced density matrix $\rho_R = \mathrm{Tr}_{0, \ldots, b}\, \rho$ of the right block.
Since at most $\chi$ of them are nonzero, we obtain
\begin{align}
  E_{\mathrm{F}}(L{:}R) \leq S(\rho_R) \leq \log \chi,
  \label{eq:bound}
\end{align}
where $S$ is the von Neumann entropy and $E_{\mathrm{F}}$ is the entanglement of formation~\cite{Bennett:1996gf} between $L$ and $R$.
A mixed state can be decomposed into pure states in many ways, and $E_{\mathrm{F}}$ is the average entanglement entropy of these pure states for the decomposition that makes it smallest.
The first inequality holds for any state.
In each pure state of a decomposition, the entanglement entropy is the entropy of its reduced state on $R$.
By the concavity of the entropy, the average of these entropies cannot exceed the entropy of the average of the reduced states, which is $\rho_R$.
The mutual information is bounded by the same entropy, $I(L{:}R) \leq 2 S(\rho_R)$, by the Araki--Lieb inequality~\cite{Araki:1970ba}.
The entropy $S(\rho_R)$ thus limits all correlations between the two blocks, not only their entanglement.

We call $S(\rho_R)$ the block entropy.
Note that the block $R$ is mixed both when it is entangled with $L$ and when the whole state is mixed, and the block entropy does not tell the two apart.
When the whole state is strongly mixed, it mostly reflects that mixedness and only bounds the entanglement.
In a general MPDO, the inner indices of the sites in $R$ are also in use, and the bond dimension does not limit the block entropy, which can be as large as the size of $R$ allows.
In the single-input TNRC, by contrast, $\chi$ limits the mixedness of each right block as well.

As we show in sec.~\ref{sec:esp}, the TNRC is chaotic in all our tests with $\chi \geq 2$ when the truncations simply discard the smaller singular values.
We therefore modify both truncations.
Let $s_1 \geq s_2 \geq \cdots$ be the singular values of a split and $D$ the number of values kept, with $D = \chi$ for a bond and $D = \kappa$ for an inner index.
Our truncation, which we call the tapered truncation, keeps the $D$ largest values but maps them as
\begin{align}
  s_k \mapsto \eta \, s_k \left[ 1 - \left( \frac{s_{D+1}}{s_k} \right)^{p} \right], \qquad k = 1, \ldots, D,
  \label{eq:taper}
\end{align}
where $s_{D+1}$ is the largest discarded value, $p > 0$ is the exponent of the taper, and $\eta$ restores the norm $(\sum_{k=1}^{D} s_k^2)^{1/2}$ of the kept values.
Values far above the threshold $s_{D+1}$ are kept almost unchanged, while those close to it are damped, so the kept spectrum tapers off toward the threshold instead of ending in a step.
The damping vanishes when nothing is truncated and grows with the largest discarded value.
The standard truncation, which leaves the kept values unchanged and which we call the hard truncation, is the limit $p \to \infty$.
At $p = 1$, the map is the subtraction $s_k \mapsto s_k - s_{D+1}$, which, up to the normalization, is the singular value soft thresholding of ref.~\cite{Cai:2010svt} with the threshold $s_{D+1}$.
Unless otherwise noted, we use $p = 1.5$, which we choose in sec.~\ref{sec:esp} by the echo-state test of sec.~\ref{sec:benchmarks}.

Modified truncations~\cite{White:2018kbw,Kvorning:2021rdf} and an artificial dissipation of long Pauli strings (products of Pauli operators on many sites)~\cite{Rakovszky:2022hss} have also been designed for the dynamics of local observables in thermalizing systems.
By contrast, the taper in our current work aims at a reservoir with fading memory, not at a faithful approximation of the dynamics.
In the single-input reservoir, the taper acts only on the bonds, since the inner truncation discards nothing.
At $\chi = 1$, the factor $\eta$ restores the single kept value, so the taper reduces to the hard truncation for any $p$.
With a single kept value at each bond, the state is a product state, and it is pure, since the rank of $\rho$ is at most $\chi$.
We call the TNRC with $\chi = 1$ the mean-field reservoir.

\subsection{Echo state network}
\label{sec:esn}

As a classical reference, we use an ESN~\cite{Jaeger:2001esn} of $N = 630$ nodes, the same number as the feature budget of the TNRC and the full QRC, with the update
\begin{align}
  \bm{r}_t = \tanh\left( W \bm{r}_{t-1} + W_{\mathrm{in}} (x_t, 1)^{\mathsf{T}} + \bm{\xi}_t \right),
  \label{eq:esn}
\end{align}
where $\bm{r}_t \in \mathbb{R}^{N}$ is the state of the nodes.
The matrix $W$ is nonzero on the edges of an undirected random graph that connects 35\% of the pairs of nodes.
Its two entries on each edge, $W_{ij}$ and $W_{ji}$, are drawn independently from the standard normal distribution.
In addition, each node has a self-loop with the probability 17.5\%, whose weight is drawn from the normal distribution with the standard deviation $0.01$.
The whole matrix is then rescaled to the spectral radius $0.98$.
The entries of $W_{\mathrm{in}}$ are drawn uniformly from $[-0.45, 0.45]$, and the entries of the noise $\bm{\xi}_t$ are drawn uniformly from $[-5 \times 10^{-4}, 5 \times 10^{-4}]$ at each step.
These parameters are common to all benchmarks of this paper and were not tuned for any of them~\footnote{
  Using a single ESN without tuning for all benchmarks is a design choice, not an attempt to weaken the ESN.
  An ESN tuned for a single benchmark would perform better on it.
}.
We draw four realizations of the ESN, which differ in the graph, in the weights $W$ and $W_{\mathrm{in}}$, and in the noise, and which we call its four graphs.
For each graph, the results are averaged over the held-out input sequences of sec.~\ref{sec:benchmarks}, and we report the range of these averages over the four graphs.

\subsection{Benchmarks}
\label{sec:benchmarks}

The single-input benchmarks measure how well a reservoir driven by a random scalar sequence reproduces functions of its past inputs.
The input $u_t$ is drawn independently and uniformly from $[-1/2, 1/2]$ and written into the reservoir as it is, so that $x_t = u_t$ in eqs.~\eqref{eq:encoding} and \eqref{eq:esn}.
We use four input sequences of 2048 steps, each of which drives a separate run from the initial state, and discard the first 256 steps of each as a washout, which leaves 1792 samples per sequence.
The readout is a ridge regression on the features, the current input, and a constant, \textit{i.e.} a linear least-squares fit with a penalty on the squared norm of the weights.
The strength of this penalty, the ridge parameter, limits overfitting and is chosen as described below.
We score a target $y$ by the capacity $C = \max(0, 1 - \mathrm{MSE} / \mathrm{Var}\, y)$, where MSE is the mean squared error of the prediction on a sequence that the readout has not seen.

The memory capacity (MC) is $\sum_{k=1}^{128} C_k$~\cite{Jaeger_2001}, where $C_k$ is the capacity for the target $u_{t-k}$.
It is the fraction of the variance of the input $k$ steps earlier that the readout recovers from the current features.
We call $k$ the delay and $C_k$ as a function of $k$ the memory function.
The largest delay of 128 lies well beyond the delays at which the memory functions of our reservoirs have decayed.
The information processing capacity (IPC)~\cite{dambre2012information} extends the targets to nonlinear functions of the past inputs.
Its targets are the products $\prod_k P_{n_k}(2 u_{t-k})$ of Legendre polynomials $P_n$ over the delays $k \geq 1$, normalized so that they are orthonormal under the uniform distribution of the inputs.
We write $C^{(d)}$ for the sum of the capacities of the products of total degree $d = \sum_k n_k$ and define $\mathrm{IPC} = C^{(1)} + C^{(2)} + C^{(3)}$.
We take delays up to $k = 32$ for $d = 1, 2$ and up to $k = 16$ for $d = 3$, which gives 1376 targets.
These limits keep the number of targets below the 1792 samples of the sequence on which they are scored.
The IPC sums the capacities of mutually orthogonal targets, so that no contribution is counted twice, and more targets than samples could not be mutually orthogonal on this sequence.
Note that $C^{(1)}$ is the part of the MC with $k \leq 32$.
In the NARMA-$n$ tasks with $n = 2$, 5, and 10, the target is
\begin{align}
  y_t = 0.3\, y_{t-1} + 0.05\, y_{t-1} \sum_{k=1}^{n} y_{t-k} + 1.5\, v_{t-n} v_{t-1} + 0.1,
  \label{eq:narma}
\end{align}
driven by $v_t = (u_t + 1/2)/2$.
This is the order-$n$ system of ref.~\cite{Kobayashi:2024kwz}, which for $n = 10$ coincides with the tenth-order system of ref.~\cite{846741}.
For these tasks, we report the normalized root-mean-square error (NRMSE), the root-mean-square error divided by the standard deviation of $y$, instead of the capacity.

The capacities and errors are evaluated on held-out data in two stages, the first of which chooses the ridge parameter.
Each of the four sequences serves in turn as the test sequence, which is used only for the final score, and the next one serves as the validation sequence.
In the first stage, the readout is fitted on the other two sequences for each ridge parameter in $\{10^{-16}, 10^{-15}, \ldots, 10\}$, and we choose the parameter that maximizes $\mathrm{MC} + \mathrm{IPC}$ on the validation sequence.
We use this parameter for all targets, the NARMA tasks included.
In the second stage, the readout is refitted with the chosen parameter on the three sequences other than the test sequence and scored on the test sequence.
With a finite number of samples, a readout can reach a small positive capacity even for a target that is unrelated to the reservoir.
We estimate this chance level, which we call the null floor, by replacing the targets and keeping everything else.
The replacement targets are computed from a fifth input sequence, which no reservoir received, so they are unrelated to the features.
The readout is fitted to them and scored on them in the same way as for the original targets, with each sequence held out in turn and with the ridge parameter chosen above.
The resulting capacities are summed as for the MC and the $C^{(d)}$.
We subtract this null floor from the MC and from each $C^{(d)}$~\footnote{
  Since the capacities are scored on held-out sequences, the null floor is small: it is below 0.01 for $N_{\mathrm{q}} \geq 4$ and for the ESN, and at most 0.2 at $N_{\mathrm{q}} = 2$.
}.
For the TNRC and the full QRC, we report the average of each quantity over the four held-out sequences and the range of the four values.

A reservoir with the echo-state property forgets its initial condition, so two copies of it that start from different states converge when they receive the same inputs.
The echo-state test, which we apply to the TNRC and to the full QRC, checks this directly.
To put two copies of a reservoir into different states, we drive them by different input prefixes of 200 steps.
We then drive both by the same 800 inputs, which we call the common inputs, and follow the distance between them.
All inputs are drawn from the distribution of the benchmark inputs.
Since two copies can converge by chance, for example when a reservoir has several stable responses to the same inputs and both copies fall onto the same one, we do this for two pairs of prefixes and thus with four copies.
A second check, whether the reservoir amplifies a small change of its input, separates the two ways in which a reservoir can lack the echo-state property.
For this check, a fifth copy receives the same inputs as one copy of the first pair, except that the first common input is raised by $10^{-3}$, which is small compared with the range of the inputs.
To compare reservoirs whose features differ in scale, we measure the distance between two copies at each common input by the root-mean-square difference of their features, divided by the spread of the features.
The spread is a single number for each reservoir, the root-mean-square deviation of the features of one copy from their averages over the common inputs.
This distance is similar to the non-stationary echo-state indicator of ref.~\cite{Kobayashi:2024kwz}, which also divides the distance by the spread of the reservoir outputs, taken there over a moving time window.

We call a reservoir chaotic if it amplifies the perturbation.
Our criterion is that the largest distance between the fifth copy and its unperturbed twin over the common inputs is more than 30 times their distance at the perturbed input.
We call it echo-state if it is not chaotic and both pairs of copies converge.
A pair counts as converged if its largest distance over the last 50 common inputs is below $10^{-3}$ and below 1\% of its largest distance over the first 10.
When the copies instead stay apart without amplifying the perturbation, we call the reservoir multistable, since a reservoir with more than one stable response to the same inputs behaves in this way~\cite{Ceni:2020echo}~\footnote{
  Note that the test cannot tell multistability from forgetting that takes longer than the 800 common inputs.
}.
The limit of $10^{-3}$ on the distance is not related to the size of the perturbation;
it is chosen above the floor of the single-precision arithmetic of the TNRC, at which the distance levels off at $2 \times 10^{-5}$--$2 \times 10^{-4}$.
To quantify how fast a reservoir forgets, we fit an exponential decay $e^{-t/\tau_{\mathrm{f}}}$, where $t$ counts the common inputs, to the distance of the first pair of copies over the range in which it exceeds ten times its median over the last 50 common inputs.
We call $\tau_{\mathrm{f}}$ the forgetting time.

\section{Single-input benchmarks}
\label{sec:results}

In this section, each reservoir is driven by a single input as described in sec.~\ref{sec:benchmarks}.
We first examine the echo-state property, which decides whether the TNRC can be used as a reservoir at all, and then turn to the capacities and to the state.

\subsection{Echo-state property}
\label{sec:esp}

\begin{figure}[t]
  \centering
  \includegraphics[width=\hsize]{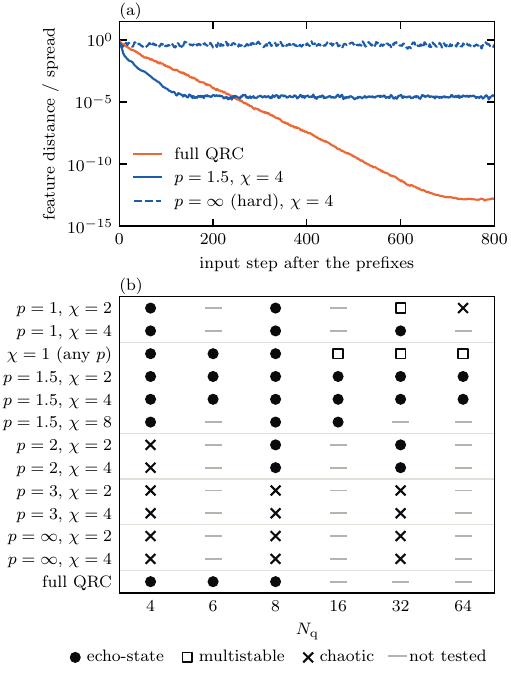}
  \caption{
    Echo-state test.
    (a) Root-mean-square distance between the features of two copies of a reservoir driven by different prefixes and then by the same inputs, divided by the spread of the features, for the first of the two pairs of prefixes.
    The reservoirs are the full QRC and the TNRC at $\chi = 4$ with the tapered ($p = 1.5$) and the hard ($p = \infty$) truncation, all at $N_{\mathrm{q}} = 8$.
    The distances of the tapered TNRC and of the full QRC decay to the floors of single- and double-precision arithmetic, respectively.
    (b) Classification of each tested reservoir as echo-state (filled circles), multistable (open squares), or chaotic (crosses) by the test of sec.~\ref{sec:benchmarks}.
    The row with $\chi = 1$ is the mean-field reservoir, which does not depend on $p$.
  }
  \label{fig:esp}
\end{figure}

Figure~\ref{fig:esp} shows the echo-state test.
With the hard truncation, the features of two copies that received different prefixes never converge,
and the perturbation of a single input grows by a factor of 400--750 within the 800 common inputs, as listed in table~\ref{tab:esp} in appendix~\ref{sec:tables}.
The hard-truncated TNRC is thus chaotic at all tested $(\chi, N_{\mathrm{q}})$, with $\chi \in \{2, 4\}$ and $N_{\mathrm{q}} \in \{4, 8, 32\}$.
On the other hand, with the tapered truncation at $p = 1.5$, the TNRC is echo-state at all tested $(\chi, N_{\mathrm{q}})$ with $\chi \geq 2$: at $\chi = 2$ and 4 for the six widths $N_{\mathrm{q}} = 4$--64 of table~\ref{tab:operating_point}, and at $\chi = 8$ for $N_{\mathrm{q}} = 4$, 8, and 16.
With the taper, the distance between the copies decreases roughly exponentially, with a forgetting time $\tau_{\mathrm{f}}$ of 3--32 inputs,
until it reaches the floor of the single-precision arithmetic.
The forgetting time tends to be longer in wider chains (see table~\ref{tab:esp}), and sec.~\ref{sec:memory} shows that the memory capacity also grows with the width.
The full QRC has the echo-state property with $\tau_{\mathrm{f}} = 13$--24, and its distance decreases down to the floor of its double-precision arithmetic.

For the other exponents, $p = 1$, 2, and 3, the outcome depends on $p$, $\chi$, and $N_{\mathrm{q}}$, as fig.~\ref{fig:esp}(b) shows.
With $p = 3$, the TNRC is chaotic at all tested points, as with the hard ($p \to \infty$) truncation.
With $p = 2$, it is chaotic at $N_{\mathrm{q}} = 4$ and echo-state at $N_{\mathrm{q}} = 8$ and 32.
With $p = 1$, it is echo-state at $N_{\mathrm{q}} = 4$ and 8 and at $(\chi, N_{\mathrm{q}}) = (4, 32)$,
multistable at $(2, 32)$, and chaotic at $(2, 64)$.
Among the tested exponents, $p = 1.5$ is the only one that passes everywhere with $\chi \geq 2$, and we use it throughout this paper.
The mean-field reservoir ($\chi = 1$) has the echo-state property up to $N_{\mathrm{q}} = 8$ but is multistable for $N_{\mathrm{q}} \geq 16$.
Its forgetting time grows from 7.3 inputs at $N_{\mathrm{q}} = 6$ to 27.0 at $N_{\mathrm{q}} = 8$ (table~\ref{tab:esp}), so its forgetting slows down before the echo-state property is lost.
We have not identified why it loses this property in the wider chains.
We mark its results at $N_{\mathrm{q}} \geq 16$ as those of a reservoir without the echo-state property.

Since a quantum channel is linear and the distance between two density matrices is bounded, the full QRC cannot be chaotic~\cite{Kobayashi:2024kwz}, so the chaos of the hard-truncated TNRC comes from the truncation itself.
This chaos resembles that of time evolution projected onto MPSs of small bond dimension by the TDVP, where the projection makes the dynamics nonlinear~\cite{Leviatan:2017vur,Hallam:2018mmi}.
In the full QRC, the only operation that brings two copies with different histories closer together is the reset of a single site, once per input.
In the TNRC, a truncation follows each two-site gate, about 400 to 5000 times per input depending on $N_{\mathrm{q}}$, and with the hard truncation the difference between two nearby states grows.
The taper damps the kept singular values at each truncation by an amount that grows with the largest discarded value,
much as the artificial dissipation of ref.~\cite{Rakovszky:2022hss} damps long Pauli strings in the evolution of an operator.
We expect this damping to also bring the two copies closer together.
This picture is heuristic, however:
it explains neither why $p = 1$, which damps the most, fails at $N_{\mathrm{q}} = 32$ and 64 with $\chi = 2$, nor why $p = 2$ fails only at the smallest tested width, $N_{\mathrm{q}} = 4$.

\subsection{Memory provided by width}
\label{sec:memory}

We now turn to the capacities and first ask where the memory of the TNRC comes from.
Figure~\ref{fig:capacity}(a) shows the memory capacity against $N_{\mathrm{q}}$, and table~\ref{tab:capacity} in appendix~\ref{sec:tables} lists the values.
For $\chi \geq 2$, it grows with the width, \textit{e.g.} from 6.4 at $N_{\mathrm{q}} = 4$ to 47.4 at $N_{\mathrm{q}} = 64$ for $\chi = 4$.
This growth takes place while the number of features stays nearly constant and the number of virtual nodes decreases, as listed in table~\ref{tab:operating_point}.
The memory is therefore provided by the width of the chain and not by more features~\footnote{
  The growth also remains when the number of virtual nodes is fixed.
  If the readout of each chain uses only the two virtual nodes nearest to $\tau/2$ and $\tau$, the memory capacity at $\chi = 4$ grows from 4.7 at $N_{\mathrm{q}} = 4$ to 47.4 at $N_{\mathrm{q}} = 64$.
  The number of features then grows with the width.
  If it is fixed as well, at 16 features given by $\expval{Z_i}$ of eight equally spaced sites at these two virtual nodes, the memory capacity still grows, from 6.0 at $N_{\mathrm{q}} = 8$ to 13.0 at $N_{\mathrm{q}} = 64$.
}.
A related scaling was derived for scrambling quantum reservoirs read out through a fixed number of measured qubits:
the lifetime of the information about past inputs can grow linearly with the number of unmeasured qubits~\cite{Zhang:2025qmz}.
The width also makes the features less redundant:
at $\chi = 4$, the effective rank of the features grows from 11 at $N_{\mathrm{q}} = 4$ to 39 at $N_{\mathrm{q}} = 64$.
It is $(\sum_i s_i)^2 / \sum_i s_i^2$, where $s_i$ are the singular values of the matrix whose rows are the features at each time, after subtraction of their time averages.

At fixed $N_{\mathrm{q}} \geq 4$, the memory capacity also grows with $\chi$.
The memory capacity of the mean-field reservoir also grows with the width, but it saturates below 10, and this reservoir has no echo-state property at $N_{\mathrm{q}} \geq 16$.
For $4 \leq N_{\mathrm{q}} \leq 8$, the full QRC has a larger memory capacity than the TNRC at each tested $\chi$.
The only exception is $N_{\mathrm{q}} = 4$ with $\chi = 8$.
In a chain of four sites, the right block of a bond has at most three qubits, so the rank of $\rho_R$ is at most 8, and a bond dimension of 8 truncates nothing.
Then the TNRC and the full QRC coincide.
From $N_{\mathrm{q}} = 32$ on, the TNRC at $\chi = 4$ exceeds the memory capacity of the full QRC at $N_{\mathrm{q}} = 8$, the widest full QRC that we could simulate.
It matches the ESN at $N_{\mathrm{q}} = 32$, and at $N_{\mathrm{q}} = 64$ the TNRC exceeds the ESN at both $\chi = 2$ and 4.

\begin{figure*}[t]
  \centering
  \includegraphics[width=\hsize]{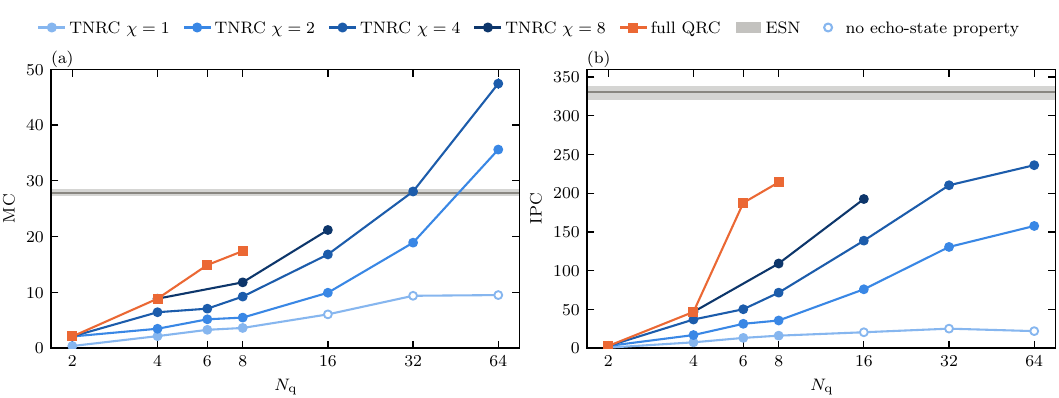}
  \caption{
    Capacities against the number of qubits $N_{\mathrm{q}}$ at a feature budget of 630.
    (a) Memory capacity and (b) IPC $= C^{(1)} + C^{(2)} + C^{(3)}$, for the TNRC at $\chi = 1, 2, 4, 8$, the full QRC, and the ESN.
    Markers are averages over the four held-out input sequences, and error bars, mostly hidden by the markers, show their range.
    The gray band shows the range of the ESN over its four random graphs, after averaging over the held-out sequences for each graph, and the line in it their mean.
    Open markers denote the mean-field reservoir at $N_{\mathrm{q}} \geq 16$, which has no echo-state property.
    At $N_{\mathrm{q}} = 2$ with $\chi \geq 2$, and at $N_{\mathrm{q}} = 4$ with $\chi = 8$, the TNRC coincides with the full QRC.
  }
  \label{fig:capacity}
\end{figure*}

\begin{figure*}[t]
  \centering
  \includegraphics[width=\hsize]{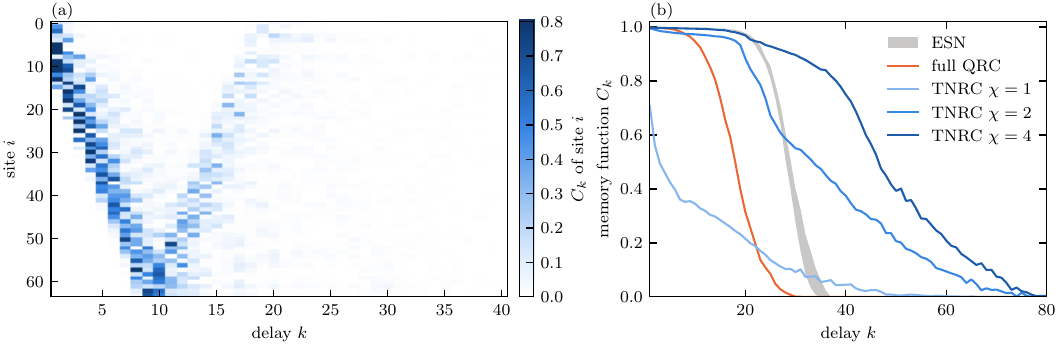}
  \caption{
    Memory of a wide chain.
    (a) Capacity $C_k$ of the single-site readout, which uses only $\expval{Z_i}$ of site $i$ at the $V = 2$ virtual nodes and a constant, for the input delayed by $k$ steps.
    The reservoir is the TNRC with $N_{\mathrm{q}} = 64$ and $\chi = 4$, and site 0 is the input site.
    The null floor is not subtracted in (a), and the color scale is cut at 0.8.
    (b) Memory function $C_k$ of the whole reservoir after subtraction of the null floor, averaged over the held-out sequences,
    for the TNRC with $N_{\mathrm{q}} = 64$ at $\chi = 1$ (no echo-state property), 2, and 4, the full QRC with $N_{\mathrm{q}} = 8$, and the ESN.
    The gray band shows the range of the ESN over its four random graphs.
    The TNRC and the full QRC have no random parameters.
    The memory capacity is the area under each curve.
  }
  \label{fig:memory}
\end{figure*}

Figure~\ref{fig:memory} shows how this memory is distributed over the sites and the delays.
Figure~\ref{fig:memory}(a) shows the capacity $C_k$ of a readout that uses only $\expval{Z_i}$ of a single site $i$, which we call a single-site readout, for $N_{\mathrm{q}} = 64$ and $\chi = 4$.
The delay of the input that such a readout recovers best grows with the distance of the site from the input site, by roughly one input for every six sites.
Sites farther from the input thus remember older inputs, as in a delay line, and a longer chain has more such sites.
The diagonal stripe of fig.~\ref{fig:memory}(a) is reflected at the far end of the chain: a second, weaker stripe at delays of about 12 to 20 runs back toward the input site.
Single-site readouts were used in the same way to follow the input along a quantum Ising chain driven at one end~\cite{Kobayashi:2024btd}.
In integrable dual-unitary circuits with a reset input, the chain acts as a delay line with perfect linear memory up to delays set by its length~\cite{Alves:2026tno}.
The TNRC differs from a delay line, however, in that its single sites recover only the recent inputs.
Whichever site is used, the capacity $C_k$ of the single-site readout exceeds 0.5 only up to $k \approx 11$ and 0.1 only up to $k \approx 20$,
whereas the memory function of the whole reservoir in fig.~\ref{fig:memory}(b) stays above 0.5 up to $k = 46$.
More than half of the memory capacity comes from the delays beyond 20 and thus from inputs that no single-site readout recovers, and that the readout of the whole reservoir recovers only by combining several observables.
These observables are mostly the $\expval{Z_i}$ of different sites: a readout of $\expval{Z_i}$ of all 64 sites, without the correlations $\expval{Z_i Z_j}$, reaches nearly the same memory capacity as the readout of all features.
For comparison, the memory function of the ESN falls below 0.5 at $k \approx 29$, and that of the full QRC at $N_{\mathrm{q}} = 8$ at $k = 18$.

We emphasize that a large memory capacity alone is no advantage over classical reservoirs.
A delay line, for example, has a memory capacity equal to its number of elements,
and a linear ESN with a nearly unitary weight matrix can reach a memory capacity close to its number of nodes~\cite{Jaeger_2001}.
Moreover, the capacities of a reservoir for mutually orthogonal targets, such as the products of Legendre polynomials of the delayed inputs, sum to at most its number of features~\cite{dambre2012information}.
A reservoir thus cannot have large capacities for all targets at once, and a large memory capacity can come at the expense of the nonlinear capacities, to which we turn next.

\subsection{Nonlinear capacities and NARMA}
\label{sec:nonlinear}

Figure~\ref{fig:capacity}(b) shows the IPC.
It also grows with the width and with $\chi$ at fixed $N_{\mathrm{q}} \geq 4$,
but it stays below that of the ESN at all tested $(\chi, N_{\mathrm{q}})$.
At $N_{\mathrm{q}} = 64$ and $\chi = 4$, the IPC grows only slightly beyond its value at $N_{\mathrm{q}} = 32$.
Table~\ref{tab:capacity} resolves the IPC of this reservoir by the degree:
the quadratic part $C^{(2)}$ exceeds that of the ESN, while the cubic part $C^{(3)}$ is only half as large as at $N_{\mathrm{q}} = 32$ and far below that of the ESN.
This drop of $C^{(3)}$ from $N_{\mathrm{q}} = 32$ to 64 coincides with the reduction of the virtual nodes from $V = 4$ to 2 by the feature budget.
We therefore cannot tell whether it is an effect of the width or of the virtual nodes.

Note also that the IPC counts delays only up to 32, and up to 16 for $d = 3$.
At $N_{\mathrm{q}} = 64$ and $\chi = 4$, the delays beyond 32 hold about a third of the memory capacity, whereas they hold almost none of that of the ESN,
so the IPC leaves out more of the capacities of the widest chains than of the ESN.
The TNRC at $\chi = 4$ approaches the IPC of the full QRC at $N_{\mathrm{q}} = 8$ at $N_{\mathrm{q}} = 32$ and exceeds it at $N_{\mathrm{q}} = 64$.
Between $N_{\mathrm{q}} = 4$ and 6, the IPC of the full QRC rises steeply~\footnote{
  At $N_{\mathrm{q}} = 4$, unlike at $N_{\mathrm{q}} = 6$ and 8, only 191 of the 630 features of the full QRC are linearly independent, and at most 255 could be, since a density matrix of four qubits has only 255 real parameters.
  The capacities sum to at most the number of linearly independent features~\cite{dambre2012information}.
}.

\begin{figure*}[t]
  \centering
  \includegraphics[width=\hsize]{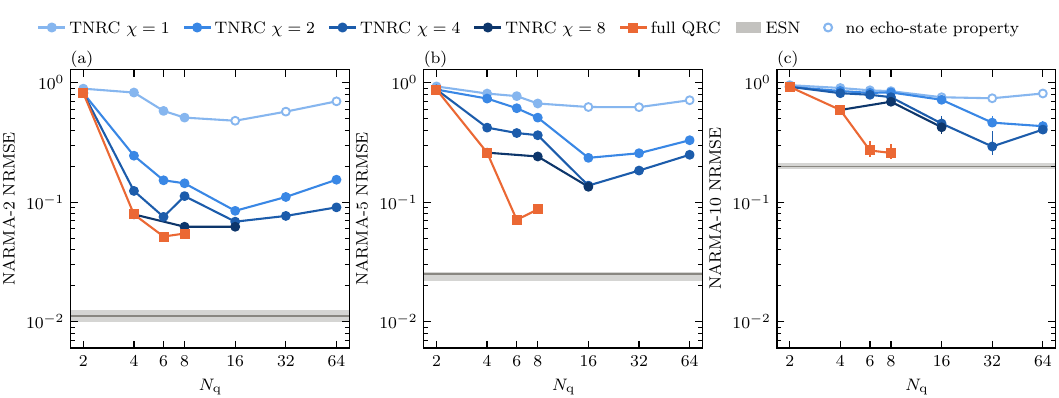}
  \caption{
    NARMA errors against the number of qubits $N_{\mathrm{q}}$.
    NRMSE of (a) NARMA-2, (b) NARMA-5, and (c) NARMA-10 on a logarithmic scale shared by the three panels, for the reservoirs of fig.~\ref{fig:capacity}.
    Markers, error bars, the gray band, and open markers are as in fig.~\ref{fig:capacity}.
  }
  \label{fig:narma}
\end{figure*}

Figure~\ref{fig:narma} shows the errors of the NARMA tasks.
The NARMA-10 error of the TNRC at $\chi = 4$ decreases with the width up to $N_{\mathrm{q}} = 32$ and rises again at $N_{\mathrm{q}} = 64$.
The errors of NARMA-2 and NARMA-5 at $\chi = 2$ and 4 are smallest at $N_{\mathrm{q}} = 16$, whereas the memory capacity and the IPC grow up to $N_{\mathrm{q}} = 64$.
From $N_{\mathrm{q}} = 16$ to 64, the number of virtual nodes decreases from $V = 9$ to 2, so, as for $C^{(3)}$, we cannot tell whether these minima are set by the width or by the virtual nodes.
The NARMA-10 errors of the ESN differ between the held-out sequences by a factor of two, which its band in fig.~\ref{fig:narma} does not show, since it gives only the range over its graphs.
Since the same sequence gives the largest error for most reservoirs, we compare the reservoirs sequence by sequence.
With each of its four graphs, the ESN has a smaller NARMA-10 error than the most accurate TNRC, the one with $N_{\mathrm{q}} = 32$ and $\chi = 4$, on each of the four sequences.
The full QRC at $N_{\mathrm{q}} = 6$ and 8 has a smaller error than this TNRC on three of them.
On NARMA-2 and NARMA-5, the ESN is also more accurate than every TNRC and than the full QRC, with each of its graphs and on each sequence.
From NARMA-2 to NARMA-10, the errors of the ESN grow much faster than the smallest error of the TNRC over all tested $\chi$ and $N_{\mathrm{q}}$.
As a result, the smallest TNRC error is five to six times that of the ESN for NARMA-2 and NARMA-5 but only 1.5 times for NARMA-10.
In our view, the NARMA tasks suit the ESN:
the target of eq.~\eqref{eq:narma} is a recurrence made of a leaky linear term and products of two variables, \textit{i.e.} of polynomial degree two, which $\tanh$ nodes with a linear readout represent well.
Note, however, that the TNRC at $N_{\mathrm{q}} = 64$ and $\chi = 4$ has a larger $C^{(2)}$ than the ESN but larger NARMA errors.
$C^{(2)}$ sums the capacities of all targets of degree two, whereas a NARMA error measures how accurately one target is fitted, so the two need not agree.

\subsection{State of the reservoir}
\label{sec:state}

We finally examine the state with which the TNRC works.
The states are diagnosed at 64 probe times of each input sequence, which are equally spaced after the washout and lie at the end of the evolution that follows an input.
Except for the connected correlations below, the state quantities are averaged over the probe times and the sequences, which we call the time average.
We measure the mixedness of the whole state by the R\'enyi-2 entropy $S_2(\rho) = -\log \mathrm{Tr}\, \rho^2$ and the correlations between the two blocks on either side of a bond by
\begin{align}
  I_2(L{:}R) = S_2(\rho_L) + S_2(\rho_R) - S_2(\rho),
  \label{eq:i2}
\end{align}
the R\'enyi-2 analog of the mutual information, which is not guaranteed to be non-negative.
The bound of sec.~\ref{sec:tnrc} on the mutual information need not hold for this analog.
We use the R\'enyi-2 entropy for these quantities because $\mathrm{Tr}\, \rho^2$ follows directly from the tensors of the MPDO, without the spectrum of $\rho$ or $\rho_L$.
The R\'enyi-2 entropy is a lower bound on the von Neumann entropy.
For the block entropy $S(\rho_R)$ of eq.~\eqref{eq:bound}, we use the von Neumann entropy itself.
For the TNRC, we obtain it from the Schmidt coefficients of the purification across each bond, recomputed from the tensors at the probe times, and for the full QRC from the density matrix.
We also compute the connected correlations $\abs{\expval{Z_i Z_{i+1}} - \expval{Z_i}\expval{Z_{i+1}}}$ from the features.
Entropies are in nats.

Figure~\ref{fig:state} shows the diagnostics of the reservoir state, and table~\ref{tab:diagnostics} in appendix~\ref{sec:tables} lists their values.
The state of the TNRC is nearly pure.
For $N_{\mathrm{q}} \geq 4$, the R\'enyi-2 entropy $S_2(\rho)$ in fig.~\ref{fig:state}(a) is at most 0.04 nats at $\chi = 2$ and 4, which corresponds to a purity $\mathrm{Tr}\, \rho^2$ of at least 0.96.
At $\chi = 8$, it is still below 0.1 nats at $N_{\mathrm{q}} = 8$ and 16.
That of the full QRC is more than ten times larger.
The only TNRC with $N_{\mathrm{q}} \geq 4$ that is not nearly pure is the one with $N_{\mathrm{q}} = 4$ and $\chi = 8$.
As noted in sec.~\ref{sec:memory}, nothing is truncated there.
The TNRC then reproduces the full QRC in each quantity, which also checks the implementation.
The two blocks on either side of a bond are only weakly correlated as well.
The R\'enyi-2 analog $I_2$ of the mutual information in fig.~\ref{fig:state}(b), averaged over the bonds, is at most 0.17 nats at $\chi = 2$ and 4 for $N_{\mathrm{q}} \geq 4$, compared to at least 0.44 nats for the full QRC.
For the TNRC, it decreases with $N_{\mathrm{q}}$ for $N_{\mathrm{q}} \geq 4$.
We use $I_2$ only to compare the size of the correlations with that of the full QRC and do not interpret this decrease, since $I_2$ is an average over the bonds and, as a R\'enyi-2 analog, need not change in the same way as the exact mutual information.

Figure~\ref{fig:state}(c) shows the block entropy, which bounds the entanglement of formation across the bond by eq.~\eqref{eq:bound}.
For each bond, we take the time average of the block entropy, and the figure shows the largest of these averages over the bonds.
For $N_{\mathrm{q}} \geq 4$, it is at most 0.12 nats at $\chi = 2$ and at most 0.24 nats at $\chi = 4$, in both cases below a fifth of the bound $\log\chi$.
For these bond dimensions, the block entropies of individual states fluctuate around the averages but stay below 0.55 nats.
At each bond, the time average of the largest eigenvalue of $\rho_R$ is at least 0.94, so a single Schmidt component carries almost all of the weight of the state.
In the full QRC, by contrast, the block entropy is 1.3--3.7 nats.
The state of the TNRC is thus much less mixed than the bond dimension would allow, with low entanglement and weak correlations between the blocks,
whereas the state of the full QRC is strongly mixed.

We finally ask whether any of these quantities follows the growth of the capacities with $\chi$.
The quantities $S_2$, $I_2$, and $S(\rho_R)$ do grow with $\chi$, as table~\ref{tab:diagnostics} shows, although they remain small as long as the bond dimension truncates the state.
The correlations between neighboring sites, which the readout observes directly, behave differently.
The connected correlations $\abs{\expval{Z_i Z_{i+1}} - \expval{Z_i}\expval{Z_{i+1}}}$, averaged over the sites and over all inputs after the washout, are 0.05--0.09 in the TNRC at $N_{\mathrm{q}} \geq 4$, as listed in table~\ref{tab:diagnostics}.
They are comparable to or larger than those of the full QRC at the same $N_{\mathrm{q}}$, possibly because the strongly mixed state of the full QRC dilutes the local correlations.
They grow slightly from $\chi = 2$ to 4 but do not change much between $\chi = 4$ and 8 at $N_{\mathrm{q}} = 8$ and 16, while the capacities keep growing.
The order-statistics (ORS) diagnostic of ref.~\cite{Domingo:2026ewg} does not follow the capacities either.
This expressivity score compares the largest probabilities of a state in the computational basis with those of random pure states, as described in appendix~\ref{sec:tables}.
It is close to zero for random pure states and strongly negative for states that are far from them.
At $N_{\mathrm{q}} = 8$, the largest width at which we interpret it, it does not change between $\chi = 2$ and 8.
The growth of the capacities from $\chi = 4$ to 8 is thus not visible in the connected correlations or in the ORS diagnostic.

\begin{figure*}[t]
  \centering
  \includegraphics[width=\hsize]{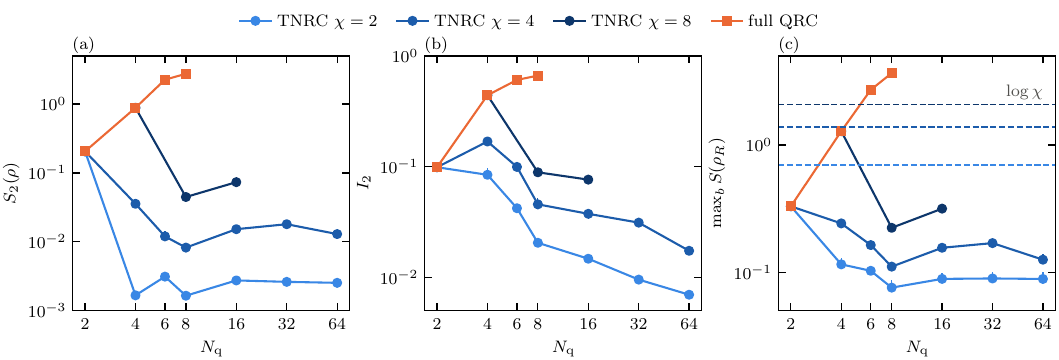}
  \caption{
    Diagnostics of the reservoir state against $N_{\mathrm{q}}$, averaged over 64 probe times in each of the four input sequences.
    (a) R\'enyi-2 entropy $S_2(\rho)$, (b) R\'enyi-2 analog $I_2$ of the mutual information averaged over the bonds, and (c) the largest time-averaged block entropy $S(\rho_R)$ over the bonds,
    for the TNRC at $\chi = 2, 4, 8$ and the full QRC.
    Error bars, mostly hidden by the markers, show the range of the averages of the four input sequences for the TNRC.
    The dashed lines in (c) mark the bound $\log\chi$ of eq.~\eqref{eq:bound} for $\chi = 2$, 4, and 8 from bottom to top.
    At $N_{\mathrm{q}} = 2$, and at $N_{\mathrm{q}} = 4$ with $\chi = 8$, the TNRC coincides with the full QRC.
    The mean-field reservoir is a product state with $S_2 = I_2 = S(\rho_R) = 0$ and is not shown.
  }
  \label{fig:state}
\end{figure*}

\section{Multivariate forecasting}
\label{sec:sticm}

\subsection{Experimental setup}
\label{sec:sticm_setup}

The STICM~\cite{Peng:2024sticm} forecasts a target variable $y$ from a window of $M$ past observations of several variables.
It rests on the spatiotemporal information transformation~\cite{Ma:2018rde,chen2020autoreservoir}, which maps the values of many variables at one time to the values of the target at several consecutive times.
We number the times of the window by $s = 0, \ldots, M-1$.
An encoder maps the observations up to each time $s$ to $L$ values $\Phi_{s,l}$, which are trained to represent the delay embedding~\cite{Takens:1981} of the target, its values at the time $s$ and at the $L - 1$ times that follow,
\begin{align}
  \Phi_{s,l} \approx y_{s+l}, \qquad l = 0, \ldots, L-1.
  \label{eq:embedding}
\end{align}
The entries with $s + l \leq M-1$ are fitted to the known values of the target, and those with $s + l \geq M$ refer to the future.
Several entries refer to the same future time, and the forecast of the $L - 1$ future values $y_d$ with $d = M, \ldots, M+L-2$ is their average,
\begin{align}
  \hat{y}_d = \frac{1}{M+L-1-d} \sum_{s+l=d} \Phi_{s,l}.
  \label{eq:prediction}
\end{align}
In ref.~\cite{Peng:2024sticm}, the encoder is a neural network that is trained together with a decoder, which reconstructs the observations from the values $\Phi_{s,l}$.
We use our implementation of this method as a trained reference.
Its encoder is a temporal convolutional network (TCN)~\cite{Bai:2018tcn}, and we call the method TCN-STICM.

We replace the trained encoder by a frozen reservoir followed by a linear readout.
Each reservoir is run once over the whole time series, and for each $l$ a ridge regression fits $y_{s+l}$ to the features of the reservoir at the time $s$.
The windows before a fixed time are training windows, and the later ones are evaluation windows.
The fit uses the pairs $(s, l)$ for which both times lie in the known part of a training window, and the same $L$ regressions serve all windows.
For the TNRC, each of the $Q$ input variables is fed to its own site of a chain of $N_{\mathrm{q}} = Q$ qubits,
and each site $i$ is reset with the weight $\varepsilon$ by the channel
\begin{align}
  \mathcal{E}^{(i)}_{x}(\rho) = (1 - \varepsilon)\, \rho + \varepsilon\, \dyad{\psi(x)}_i \otimes \mathrm{Tr}_i\, \rho,
  \label{eq:partial_reset}
\end{align}
with $\ket{\psi(x)}$ of eq.~\eqref{eq:encoding} and $x$ the value of the variable fed to site $i$.
For $\varepsilon = 1$, which we call a full reset, the state right after the encoding is a product state that depends only on the current input, so the reservoir has no memory of earlier inputs.
It is then an extreme learning machine (ELM)~\cite{Huang:2006elm} of the current input, a fixed hidden layer without recurrence followed by a trained readout, here a quantum ELM~\cite{Mujal:2021crg,Innocenti:2022bcd}.
Note that the forecast of eq.~\eqref{eq:prediction} still combines the values $\Phi_{s,l}$ of several times $s$, but each of them is then computed from the inputs of a single time.
For $\varepsilon < 1$, which we call a partial reset, part of the previous state survives each input, and the reservoir has memory.
Quantum reservoirs have been tuned between an ELM and a reservoir with memory in similar ways, by the number of qubits that are reset at each input~\cite{Ramon-Escandell:2026nbi} or by the strength of a measurement of each qubit~\cite{Morgui-Sancho:2026glt}.
We use $\varepsilon \in \{1, 0.5, 0.2\}$ and $\chi \in \{1, 2, 4\}$, with $\kappa = 2\chi$, the tapered truncation at $p = 1.5$, and the evolution time $\tau = 1/J$.
The features are the observables of sec.~\ref{sec:qrc}, with the number of virtual nodes chosen so that each encoder has about 600 features.
For chains of eight sites, we also use the full QRC with the same reset weights as an encoder.

With several input sites, the inner indices of all input sites are in use, and the Schmidt spectra at the bonds are no longer fixed by $\rho$ as they are in sec.~\ref{sec:tnrc}.
We therefore compress the purification after each encoding by a rotation of the inner indices, which does not change $\rho$ but frees bond dimension for the correlations within $\rho$.
We call it the purification sweep and describe it in appendix~\ref{sec:purification}.

We compare the TNRC encoders with the following references.
The raw-input readout is the linear readout of the input variables themselves, without any encoder.
The local random features are a classical ELM that receives the inputs in the order of the chain: each of its units applies $\tanh$ to a random linear combination of the inputs of a band of neighboring sites.
The delay polynomial of a target takes the monomials up to the third degree in the values of the target at the current and the three preceding time steps as the features of the linear readout, as in nonlinear vector autoregression~\cite{Gauthier:2021ngrc}.
ESN-STICM uses the ESN of sec.~\ref{sec:esn}, with the parameters given there, as a frozen encoder, in which every node receives all inputs.

For each evaluation window, we compute the Pearson correlation coefficient (PCC) and the root-mean-square error (RMSE) between the $L - 1$ predicted and true values.
We report the median over the windows, which we call the median window PCC or RMSE, averaged over the targets and, where an encoder has them, over its training seeds or random draws.
Since the evaluation windows overlap, we estimate 95\% intervals by a moving-block bootstrap over the windows~\cite{Kunsch:1989boot}.
Each resample of the windows is applied to all encoders, and the interval of a difference between two encoders is taken from the differences within the resamples, which we call a paired interval.
Where we quote the paired interval of a difference, it is given in brackets after the difference,
and where we quote a difference without an interval, its paired interval excludes zero.
These intervals describe the sampling of the evaluation windows only.
Appendix~\ref{sec:sticm_tables} gives the remaining settings and the tables of the results, and the implementation details that do not affect the reading of the results are left to the code.

\subsection{Coupled Lorenz-63 system}
\label{sec:lorenz}

The coupled Lorenz-63 system of refs.~\cite{chen2020autoreservoir,Peng:2024sticm} consists of 30 cells coupled in a one-way ring through their $x$ variables,
\begin{align}
  \begin{split}
    \dot{x}_j &= \sigma (y_j - x_j) + c\, x_{j-1}, \\
    \dot{y}_j &= x_j (r - z_j) - y_j, \\
    \dot{z}_j &= x_j y_j - \beta z_j,
  \end{split}
  \label{eq:lorenz}
\end{align}
with $\sigma = 10$, $r = 28$, $\beta = 8/3$, $c = 0.1$, and $x_{-1} \equiv x_{29}$.
We use $M = 50$ and $L - 1 = 15$, and all results are for a single trajectory.
We use this system in two settings.
In the first, which we call selected inputs, the inputs are $Q = 8$ or 32 of the 90 variables, selected for each of the targets $x_0$, $x_{10}$, and $x_{20}$.
In the second, which we call partial observation, the inputs are the variables $x_j$ of the 30 cells, and each of them is a target.

\begin{figure*}[t]
  \centering
  \includegraphics[width=\hsize]{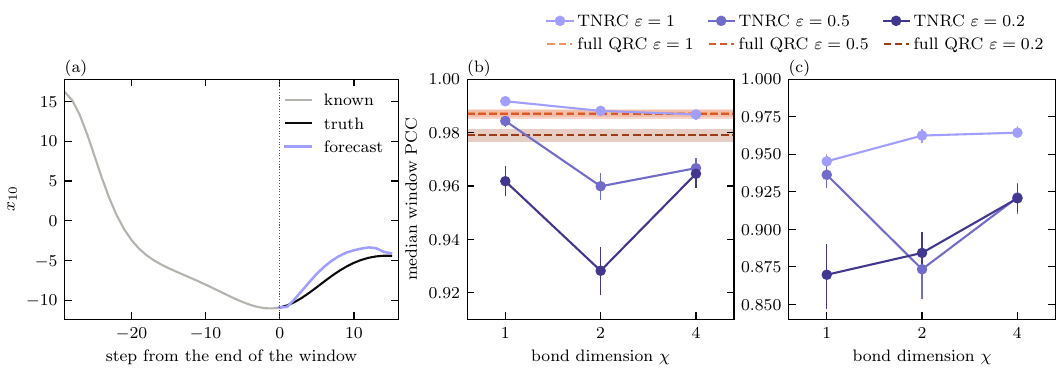}
  \caption{
    Forecasting of the coupled Lorenz-63 system from $Q$ selected inputs with frozen TNRC encoders and the linear readout.
    (a) One evaluation window of $x_{10}$ at $Q = 32$ and its forecast: the last 30 of the $M = 50$ known values of the window, the true values that follow it, and the forecast of the TNRC with $\chi = 4$ and $\varepsilon = 1$.
    The vertical dotted line marks the last known value.
    The window is the one whose PCC of this forecast, 0.967, is the median over the evaluation windows for this target.
    (b), (c) Median window PCC against the bond dimension $\chi$ for the reset weights $\varepsilon = 1$ (no memory), 0.5, and 0.2 at (b) $Q = 8$ and (c) $Q = 32$, averaged over the three targets.
    The dashed horizontal lines in (b) show the full QRC encoder at $Q = 8$ with the same reset weights, of which those for $\varepsilon = 1$ and 0.5 nearly coincide.
    The error bars, and the bands around the dashed lines, are 95\% moving-block bootstrap intervals over the evaluation windows.
    Note that the vertical scales of (b) and (c) differ.
  }
  \label{fig:sticm}
\end{figure*}

With selected inputs, the current inputs nearly determine the forecast.
The selected inputs of a target are the variables that are best reconstructed from its history, as detailed in appendix~\ref{sec:sticm_tables}, and they contain all three variables $x_j$, $y_j$, and $z_j$ of the target cell.
They are placed on the chain in the order of their index, so the variables of a cell sit on neighboring sites.
Accordingly, the local random features with a band of three sites, which have no memory, reach a median window PCC of 0.999 at $Q = 8$ and 0.980 at $Q = 32$, as listed in table~\ref{tab:lorenz} in appendix~\ref{sec:sticm_tables},
and a quadratic model of the one-step change of the inputs, iterated over the future steps, which the table lists as the iterated quadratic model, reaches 1.000.
Figure~\ref{fig:sticm}(a) shows an example of a forecast, and fig.~\ref{fig:sticm}(b) and (c) show the median window PCC of the TNRC encoders against $\chi$.
Without memory ($\varepsilon = 1$), they exceed the raw-input readout, which reaches only 0.677 at $Q = 8$ and 0.646 at $Q = 32$.
The bond dimension has only a small effect on their PCC~\footnote{
  At $Q = 8$, for the inputs of the target $x_0$, the features of the TNRC with $\chi = 4$ and $\varepsilon = 1$ agree with those of the full QRC to a root-mean-square difference of $3 \times 10^{-5}$, as shown in appendix~\ref{sec:purification}.
},
and the order of the inputs along the chain matters more: on four random orders of the inputs, the shuffled TNRC of table~\ref{tab:lorenz}, the PCC of the encoder with $\chi = 4$ at $Q = 32$ falls on average from 0.964 to 0.723.
Memory does not help here.
Compared to $\varepsilon = 1$, the partial reset with $\varepsilon = 0.2$ lowers the PCC at each bond dimension and at both $Q$, and likewise for the full QRC.
With memory, the PCC is lowest at $\chi = 2$ in three of the four cases ($\varepsilon = 0.5$ and 0.2 at each $Q$).
The local random features exceed each TNRC encoder at both $Q$.
ESN-STICM, which is not tuned for this task, lies within the range of the TNRC encoders at $Q = 8$ but reaches only 0.604 at $Q = 32$, which is consistent with the role of the order of the inputs, since each of its nodes receives all inputs.
TCN-STICM reaches 0.997 at $Q = 8$ and 0.964 at $Q = 32$, so the frozen TNRC encoders without memory come close to the trained encoder in this setting.

With partial observation, the variables $y_j$ and $z_j$ of a target cell have to be inferred from the history of the observations.
The 30 observed variables are fed to a chain of 30 sites in the order of the cells.
The classical references confirm that past observations help in this setting, as table~\ref{tab:xonly} in appendix~\ref{sec:sticm_tables} shows.
The local random features in which each unit sees a single input reach a median window PCC of 0.906 with an RMSE of 3.47.
When each unit also sees the three preceding values of its input, they reach 0.921 with an RMSE of 1.99, and the delay polynomial reaches 0.970 with an RMSE of 0.98.

\begin{figure*}[t]
  \centering
  \includegraphics[width=0.667\hsize]{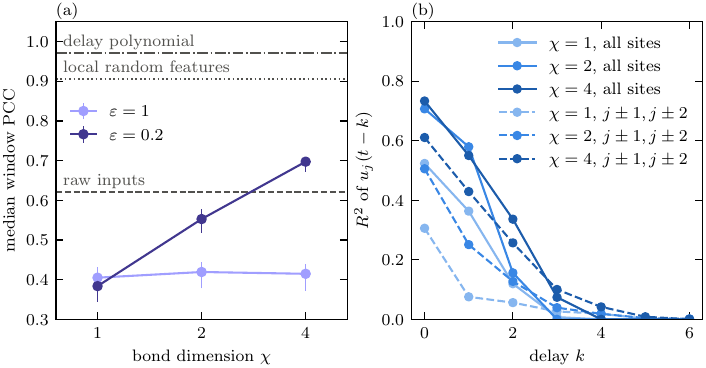}
  \caption{
    Partial observation of the coupled Lorenz-63 system.
    The inputs are the variables $x_j$ of the 30 cells, and each of them is a target.
    (a) Median window PCC of the TNRC encoders with the linear readout against the bond dimension $\chi$ for the reset weights $\varepsilon = 1$ (no memory) and 0.2, averaged over the 30 targets, with 95\% moving-block bootstrap intervals over the evaluation windows.
    The horizontal lines mark the raw-input readout, the local random features in which each unit sees a single input, and the delay polynomial, whose values are listed in table~\ref{tab:xonly}.
    The encoders with $\chi = 8$ and with other reset weights are listed there but not shown in (a).
    (b) Held-out $R^2$ of the input $u_j(t - k)$ of site $j$ against the delay $k$ for the TNRC with $\varepsilon = 0.2$ at $\chi = 1$, 2, and 4 driven by independent standard normal inputs, averaged over five sites $j$ away from the ends of the chain.
    Solid lines use the features of all sites, and dashed lines those of the sites $j \pm 1$ and $j \pm 2$ alone.
  }
  \label{fig:xonly}
\end{figure*}

Figure~\ref{fig:xonly}(a) shows the median window PCC of the TNRC encoders against $\chi$.
Without memory, they reach 0.405--0.419, below the 0.622 of the raw-input readout, and the bond dimension changes their PCC only within the bootstrap uncertainty.
We attribute this deficit to their features, which mix the input of a site with those of neighboring sites, here the variables $x$ of other cells.

With memory, by contrast, the bond dimension has a large effect.
At $\varepsilon = 0.2$, the PCC is 0.384, 0.553, and 0.697 at $\chi = 1$, 2, and 4.
Compared to $\varepsilon = 1$ at the same $\chi$, the memory changes the PCC by $-0.021$ [$-0.058$, 0.018] at $\chi = 1$, by $+0.133$ [0.106, 0.168] at $\chi = 2$, and by $+0.283$ [0.255, 0.318] at $\chi = 4$.
The memory thus helps the linear readout only at $\chi = 2$ and 4, and at $\chi = 4$ the encoder exceeds the raw-input readout by 0.076 [0.056, 0.105], with an RMSE lower by 24\%.
At $\varepsilon = 0.5$, the change is $-0.069$ [$-0.102$, $-0.039$] at $\chi = 1$ and $+0.050$ [0.019, 0.078] at $\chi = 4$, the two bond dimensions that we ran with this weight.
The effect of the bond dimension thus grows as the reset becomes weaker.
The encoders with $\varepsilon = 0.2$ pass the echo-state check of appendix~\ref{sec:sticm_tables}, a shorter variant of the echo-state test of sec.~\ref{sec:benchmarks} on the inputs of the task.

To examine what the bond dimension changes, we drive the encoder with $\varepsilon = 0.2$ by standard normal inputs $u_j(t)$ that are independent between the sites $j$ and the times $t$.
We fit the input $u_j(t - k)$ of a site at the delay $k$ by a ridge regression on the features and compute $R^2$ on held-out steps.
Figure~\ref{fig:xonly}(b) shows the result.
The sum of $R^2$ over the delays $k = 1$ to 6 is 0.49, 0.74, and 0.96 at $\chi = 1$, 2, and 4.
From the features of the neighboring sites $j \pm 1$ and $j \pm 2$ alone, it grows faster with $\chi$, from 0.18 to 0.44 and 0.84.
The bond dimension thus increases the memory that the partial reset leaves in the chain, and more of it can be read from the neighboring sites.
The encoder with $\varepsilon = 0.2$ keeps more of the past inputs at larger $\chi$, but it also represents the current input better: $R^2$ at $k = 0$ is 0.52, 0.71, and 0.73.
Both may contribute to its gain.

The growth of the PCC with $\chi$ does not continue to $\chi = 8$, which we ran only with $\varepsilon = 0.2$.
There, the PCC is 0.564, lower than at $\chi = 4$ by 0.133 [0.115, 0.151], although the fits of the random inputs above give nearly the same $R^2$ as at $\chi = 4$.
We leave the reason for this drop open and restrict the statements on the bond dimension in this section to $\chi \leq 4$.

The TNRC with memory is not the best encoder for this task, however.
The local random features and the delay polynomial are more accurate~\footnote{
  So is a TNRC without memory whose inputs are kept apart.
  To reduce the mixing of neighboring inputs, we placed the 30 inputs on every fourth site of a chain of 120 sites and fully reset the sites between them to $\ket{0}$ after each input.
  At $\chi = 1$, this encoder reaches 0.739, above the encoder with $\varepsilon = 0.2$ at $\chi = 4$ by 0.042 [0.028, 0.061], so the arrangement of the inputs alone gains more than the memory does.
  With the inputs on every second site of a chain of 60 sites, the PCC is lower and falls from 0.685 at $\chi = 1$ to 0.397 at $\chi = 4$, as listed under spaced inputs in table~\ref{tab:xonly}.
}.
ESN-STICM reaches 0.578.
TCN-STICM is trained separately for each target, so we trained it on the 30 inputs of this setting for three of the targets only, $x_0$, $x_{10}$, and $x_{20}$.
It reaches 0.566 on them, whereas the TNRC with $\varepsilon = 0.2$ at $\chi = 4$ reaches 0.705 on the same three targets.
The low PCC of the frozen encoders is thus not a consequence of freezing the encoder.

We also tried to provide memory through the width of the chain, as in the single-input reservoir.
To this end, we placed the inputs on every second site of a chain of 60 sites, fully reset the input sites by the inputs, and did not reset the sites between them, which we call memory sites.
Without a reset of the memory sites, two copies of these encoders do not converge in the echo-state check at $\chi = 2$ and 4, for which sec.~\ref{sec:discussion} gives a possible cause.
We therefore reset each memory site to $\ket{0}$ with a weight $\gamma$ after each input.
Of the weights we tested, $\gamma = 0.2$ is the smallest with which they pass the check at each of $\chi = 1$, 2, and 4.
With this reset, the encoders reach 0.584, 0.645, and 0.548 at $\chi = 1$, 2, and 4.
Compared to the same chain with the sites between the inputs fully reset, the spaced inputs of table~\ref{tab:xonly}, the memory sites change the PCC by $-0.101$ [$-0.127$, $-0.083$] at $\chi = 1$, by $+0.106$ [0.074, 0.137] at $\chi = 2$, and by $+0.152$ [0.106, 0.176] at $\chi = 4$, so this memory also helps only at $\chi = 2$ and 4.
At $\chi = 4$, they are lower than the encoder with $\varepsilon = 0.2$ by 0.149 [0.121, 0.182].

To summarize, with partial observation a partial reset gives the TNRC encoder a memory that improves the forecast of the linear readout at $\chi = 2$ and 4 but not at $\chi = 1$, and up to $\chi = 4$ a larger bond dimension lets the chain keep more of the past inputs~\footnote{
  We also trained a neural-network readout with one hidden layer in place of the linear readout, for METR-LA and for the targets $x_0$, $x_{10}$, and $x_{20}$ of the Lorenz system in both settings.
  With partial observation, it does not improve on the PCC of the linear readout.
  With selected inputs, its PCC at $\varepsilon = 0.2$ grows with $\chi$, and the memory improves its forecast for one encoder, that with $\chi = 4$ at $Q = 32$.
  On METR-LA, no encoder with this readout has a higher PCC than the raw-input readout beyond the statistical uncertainty.
}.
This is consistent with the single-input results of sec.~\ref{sec:results}, where the memory capacity of the chain grows with $\chi$.
We have not shown, however, that the bond dimension acts in the same way in both settings.

\subsection{METR-LA traffic data}
\label{sec:metrla}

The METR-LA data~\cite{Li:2018dcrnn} hold the speeds of 207 loop detectors on Los Angeles freeways over four months, which we average over 10-minute bins.
The target is one detector, and the inputs are $Q = 8$ or 32 of the detectors, selected for the target in the same way as for the Lorenz system.
We use $M = 60$ (10 hours) and $L - 1 = 19$ (3 hours and 10 minutes).
We subtract a daily climatology, the mean of the training values at each time of day, from each detector and add it back to the predictions.
Since the PCC within a window means little when the speed hardly varies, we use only the windows, for training and evaluation, whose future speeds at the target have a standard deviation above 4 mph.
This selection uses the future values, so it defines the evaluation set and could not be applied at prediction time.

Table~\ref{tab:metrla} in appendix~\ref{sec:sticm_tables} summarizes the results.
The raw-input readout reaches a median window PCC of 0.789 at $Q = 8$ and 0.798 at $Q = 32$.
No encoder, TCN-STICM included, exceeds it with an interval of the difference that excludes zero.
The TNRC encoders reach 0.74--0.81.
Two of them, those with $\varepsilon = 1$ at $\chi = 1$ and 2, lie below the raw-input readout at $Q = 8$ with an interval that excludes zero.
The window PCC is dominated by the daily cycle: the climatology alone, used as the forecast, reaches 0.842, although its RMSE is the largest.
In the RMSE, three encoders are lower than the raw-input readout with intervals that exclude zero: TCN-STICM at $Q = 8$ and the TNRC encoders with $\chi = 1$ and $\varepsilon = 1$ and 0.2 at $Q = 32$.
The differences are 1.0--1.3 mph, less than a tenth of the RMSE of the raw-input readout.
With about 25 comparisons per metric, a few intervals that exclude zero are expected by chance.
Table~\ref{tab:metrla} further lists the rPCC, the PCC between the predicted and the true residuals over the climatology.
TCN-STICM at $Q = 8$ is also the only encoder whose rPCC exceeds that of the raw-input readout with an interval that excludes zero.
With a single target detector and at most 32 input detectors, we read METR-LA as a null result for the frozen encoders rather than as evidence for or against any of them.

\section{Summary and discussion}
\label{sec:discussion}

We have studied the TNRC, the MPDO simulation of a quantum reservoir at small bond dimension, as a reservoir.
With the hard truncation of the singular values, it was chaotic at all tested $(\chi, N_{\mathrm{q}})$ with $\chi \geq 2$.
The tapered truncation at $p = 1.5$ restored the echo-state property at all tested points with $\chi \geq 2$, in chains of up to 64 qubits.
The memory of the resulting reservoir was provided by its width: at a fixed feature budget, the memory capacity grew with the width and at 64 qubits exceeded that of the ESN.
This is not an advantage over classical reservoirs, since a delay line, or an ESN tuned for memory, can have as large a memory capacity, and the ESN had a larger IPC and smaller NARMA errors.
The point is rather that this memory required little entanglement.
The state was nearly pure, and for $N_{\mathrm{q}} \geq 4$ and $\chi = 2$ and 4 the time-averaged block entropy, which bounds the entanglement of formation across a bond, stayed below a fifth of its bound $\log\chi$.

As a frozen encoder in the STICM, the TNRC obtained its memory from a partial reset of the input sites.
When only the $x$ variable of each cell of the coupled Lorenz-63 system was observed, this memory improved the forecast of the linear readout at $\chi = 2$ and 4 but not at $\chi = 1$.
When the inputs contained all three variables of the target cell, it did not improve the forecast of the linear readout at any bond dimension.
The memory thus helped only where the forecast needs the past inputs: the three variables of a cell nearly determine its future, whereas a single variable does not.
Simple classical models of the same inputs were nevertheless more accurate than the TNRC encoders in both settings of the Lorenz system, and on METR-LA the encoders improved on a linear readout of the raw inputs only slightly, if at all.
We also tried to provide the memory through the width, as in the single-input reservoir, by memory sites that receive no input.
These encoders needed a reset of the memory sites to pass the echo-state check at $\chi = 2$ and 4, and at $\chi = 4$ they were less accurate than the encoder with a partial reset.
A possible cause of the failed check lies in the purification: when some sites are not reset, the purification sweep removes only part of the states discarded by the resets from the Schmidt spectra at the bonds, and what is left there can give the features a dependence on earlier inputs, as it does without the sweep in appendix~\ref{sec:purification}.
Whether a larger $\kappa$ or a different sweep removes the need for this reset is left for future work.

Although the memory required little entanglement, the bond dimension mattered.
At fixed width $N_{\mathrm{q}} \geq 4$, the capacities grew with $\chi$ up to the largest tested value, chains of $N_{\mathrm{q}} \geq 16$ needed $\chi \geq 2$ for the echo-state property, and with partial observation of the Lorenz system the difference between $\chi = 4$ and $\chi = 1$ widened as the memory of the encoder grew longer.
The effect is not monotonic in the STICM: at $\chi = 8$, which we ran only with partial observation, the forecast was less accurate than at $\chi = 4$.
From $\chi = 4$ to 8, the capacities of the single-input reservoir kept growing, whereas the connected correlations and the ORS diagnostic hardly changed, and the block entropy grew but stayed far below its bound.
These diagnostics thus do not single out a property of the state through which the bond dimension acts.
In particular, we do not attribute the performance of the TNRC to entanglement.
G\"otting \textit{et al.}~\cite{Gotting:2023iye} reported for reservoirs of three and four qubits that a high degree of entanglement is a prerequisite for the more complex dynamics that gives a quantum reservoir a higher memory capacity.
Since the TNRC is a classical dynamical system, our results do not contradict theirs.
They suggest, however, that entanglement is not the only source of a large memory capacity: in a simulated reservoir of this kind, it can come from the width of the chain at a small block entropy, as it can in a classical delay line.
Palacios \textit{et al.}~\cite{Palacios:2024tlc} found for a five-qubit spin reservoir with noise that the IPC follows the coherence of the state rather than its entanglement, which is another case in which the capacities of a reservoir do not follow its entanglement.

The single-input TNRC is not an approximation of the full QRC.
Their features differ, as shown in appendix~\ref{sec:convergence}, and so do their capacities.
The reason is the one-sided purification: with only the inner index of the input site in use, a bond dimension $\chi$ has to discard the weight of $\rho_R$ beyond its $\chi$ largest eigenvalues, and in the strongly mixed state of the full QRC this weight is large.
The TNRC as we define it therefore cannot reproduce the state of the full QRC, except where $\chi$ reaches the largest possible rank of $\rho_R$.
Guo and Yang~\cite{Guo:2023dqn} found a related limitation for noisy random circuits: their simulations with locally purified density operators, which are MPDOs, break down at the crossover to the regime dominated by noise, where the state is strongly mixed as in our full QRC.
M\"uller \textit{et al.}~\cite{Muller:2024ckl} avoided this breakdown by sweeps of unitaries on the inner indices of neighboring sites, of which our purification sweep is an example.
In the single-input TNRC, such a sweep would make the purification no longer one-sided, and we have not tested whether it would bring the TNRC closer to the full QRC.
The comparisons with the full QRC in this paper are thus comparisons of two reservoirs with the same Hamiltonian and encoding, made benchmark by benchmark, not tests of the accuracy of the simulation.

Several limitations should be kept in mind.
First, the TNRC is a classical dynamical system rather than a model of a quantum device, and the echo-state property and the capacities that we report belong to this system.
Second, its echo-state property depends on the taper exponent: $p = 1.5$ was chosen by the echo-state test among seven values, the five of fig.~\ref{fig:esp}(b) and $p = 1.25$ and 1.75 from a preliminary scan with one pair of prefixes, and it is the only one of them that passes the test at all tested points with $\chi \geq 2$.
Third, the TNRC is much slower than the ESN, although faster than the full QRC at $N_{\mathrm{q}} = 8$~\footnote{
  At $\chi = 4$, one input took on average 0.16~s at $N_{\mathrm{q}} = 8$ and 3.4~s at $N_{\mathrm{q}} = 64$, just-in-time compilation included, compared to 2.2~s for the full QRC at $N_{\mathrm{q}} = 8$ and less than 1~ms for the ESN.
  These times were measured single-threaded on a laptop CPU (Intel Core i5-1235U) with other jobs running in parallel.
}.
Fourth, the features of the full QRC are exact expectation values, without the sampling noise of a quantum reservoir on hardware.
Finally, all results are for one Hamiltonian, one evolution time per benchmark, and one encoding $\ket{\psi(x)}$ of the input, and the forecasts are for a single trajectory of the Lorenz system and a single target detector of METR-LA.

Several directions for future work follow.
The TNRC could be run with other modified truncations, such as the density-matrix truncation of an MPO~\cite{White:2018kbw}, which keeps the expectation values of local operators unchanged, or with an artificial dissipation of long Pauli strings~\cite{Rakovszky:2022hss}, and the taper exponent could be scanned more finely between $p = 1$ and the hard truncation.
Since tensor-network algorithms with truncated SVDs can be differentiated by automatic differentiation~\cite{Liao:2019bye} and our MPDO simulation is written in JAX~\cite{jax}, the Hamiltonian and the encoding of the TNRC could be trained together with the readout.
The TNRC could also be tested on tasks with quantum inputs~\cite{Collcomas:2026tpq}, with the input states given as MPDOs.
In summary, our results suggest, though do not prove, that at the operating point of the single-input benchmarks a tensor-network simulation of a quantum reservoir at small bond dimension can serve as a reservoir whose memory is provided by its width, with a nearly pure state that has small correlations across each bond.

\begin{acknowledgments}
  This paper is based on results obtained from a project, JPNP25014, subsidized by the New Energy and Industrial Technology Development Organization (NEDO).
  Part of the results of this research were obtained with support from the ``NEDO Challenge, Quantum Computing `Solve Social Issues!'\,'' by NEDO (New Energy and Industrial Technology Development Organization) under Japan's Ministry of Economy, Trade and Industry.
\end{acknowledgments}

\section*{Data availability}

The datasets generated and analyzed during the current study are available from the authors upon request,
except the METR-LA data, which are openly available through the repository of ref.~\cite{Li:2018dcrnn} at \url{https://github.com/liyaguang/DCRNN}.

\section*{Code availability}

The code that produced the results of this study, which fixes the implementation details not given in the text, is available from the authors upon request.

\appendix

\section{Comparison with the full QRC}
\label{sec:convergence}

In the main body of this paper, we treat the TNRC and the full QRC as two different reservoirs, as discussed in sec.~\ref{sec:discussion}.
Here we show how far apart their features are and why.
Table~\ref{tab:convergence} compares the features for the same input sequence of 256 steps at the operating point of sec.~\ref{sec:qrc}.
At $N_{\mathrm{q}} = 2$, the TNRC reproduces the full QRC at each bond dimension $\chi \geq 2$,
and at $N_{\mathrm{q}} = 4$ it does so from $\chi = 8$ on, where the bond dimension reaches the largest possible rank of $\rho_R$.
At $N_{\mathrm{q}} = 6$ and 8, the root-mean-square difference stays at 0.17--0.23 up to $\chi = 16$, three to five times the spread of the features of the full QRC.

The reason is the one-sided purification of sec.~\ref{sec:tnrc}.
Across each bond, the Schmidt spectrum of the purification is the spectrum of $\rho_R$, so a bond dimension $\chi$ must discard the weight of $\rho_R$ beyond its $\chi$ largest eigenvalues.
Table~\ref{tab:mpdo_bound} evaluates this weight on one state of the full QRC at $N_{\mathrm{q}} = 8$, taken at the end of the evolution that follows the 40th input.
The block entropies in the table are those of this single state, not time averages as in sec.~\ref{sec:state}.
At $\chi = 4$, a one-sided purification must discard 47\% of the trace weight of $\rho_R$ at the middle bond ($b = 3$) and 69\% at the bond next to the input site ($b = 0$), and at $\chi = 16$ still 43\% at the latter.

For comparison, the truncation error of an MPO is set by the operator-Schmidt spectrum, the Schmidt spectrum of $\rho$ regarded as a vector.
The density matrix of an MPDO of bond dimension $\chi$ is an MPO of bond dimension $\chi^2$, since each of its bonds carries the bond indices of the purification and of its conjugate, so we compare $\chi$ with $\chi^2$ components of this spectrum.
At the middle bond of the same state, the components beyond the first $\chi^2 = 16$ carry 11\% of the weight of this spectrum (the sum of its squared coefficients), and those beyond the first 64 carry 2.6\%.
The one-sided purification, in comparison, discards 47\% and 24\% of the trace weight of $\rho_R$ at $\chi = 4$ and 8.
The two weights are different measures, but the comparison indicates that an MPO of bond dimension $\chi^2$ would lose much less, at the price of positivity,
in agreement with ref.~\cite{Guo:2023dqn}, where MPOs of bond dimension $\chi^2$ were more accurate than MPDOs of bond dimension $\chi$ for strongly noisy circuits.

\begin{table}[t]
  \caption{
    Root-mean-square difference between the features of the TNRC and those of the full QRC over 256 inputs, as a function of the bond dimension $\chi$ ($\kappa = 2\chi$, $p = 1.5$).
    The last column gives the spread of the features of the full QRC, their root-mean-square deviation from the time average.
    The operating point is that of table~\ref{tab:operating_point}.
  }
  \label{tab:convergence}
  \begin{tabular}{rccccc}
    \hline\hline
    $N_{\mathrm{q}}$ & $\chi = 2$ & $\chi = 4$ & $\chi = 8$ & $\chi = 16$ & Spread \\
    \hline
    2 & $<10^{-3}$ & $<10^{-3}$ & $<10^{-3}$ & $<10^{-3}$ & 0.187 \\
    4 & 0.217 & 0.193 & $<10^{-3}$ & $<10^{-3}$ & 0.088 \\
    6 & 0.233 & 0.230 & 0.210 & 0.172 & 0.052 \\
    8 & 0.196 & 0.198 & 0.195 & 0.185 & 0.041 \\
    \hline\hline
  \end{tabular}
\end{table}

\begin{table}[t]
  \caption{
    State of the full QRC at $N_{\mathrm{q}} = 8$ after 40 inputs ($\tau = 8/J$, one input site).
    For the bond between sites $b$ and $b + 1$, the columns give the entropy $S(\rho_R)$ of the block $R = \{b + 1, \ldots, 7\}$ in nats
    and the trace weight of $\rho_R$ beyond its $\chi$ largest eigenvalues, which a one-sided purification of bond dimension $\chi$ must discard.
  }
  \label{tab:mpdo_bound}
  \begin{tabular}{rccccc}
    \hline\hline
    $b$ & $S(\rho_R)$ & $\chi = 2$ & $\chi = 4$ & $\chi = 8$ & $\chi = 16$ \\
    \hline
    0 & 3.98 & 0.78 & 0.69 & 0.57 & 0.43 \\
    1 & 3.58 & 0.75 & 0.65 & 0.52 & 0.36 \\
    2 & 3.04 & 0.70 & 0.59 & 0.41 & 0.21 \\
    3 & 2.47 & 0.62 & 0.47 & 0.24 & 0    \\
    4 & 1.88 & 0.50 & 0.29 & 0    & 0    \\
    5 & 1.27 & 0.30 & 0    & 0    & 0    \\
    6 & 0.65 & 0    & 0    & 0    & 0    \\
    \hline\hline
  \end{tabular}
\end{table}

\section{Purification with several input sites}
\label{sec:purification}

With several input sites, as in the STICM encoders of sec.~\ref{sec:sticm}, the reset channel moves the discarded state of each input site into the inner index of that site, together with its correlations with the rest of the chain.
This content of the inner indices does not change $\rho$, but it enters the Schmidt spectra of the purification,
so it competes with the physical correlations for the bond dimension at each later two-site gate.

After each encoding, we therefore sweep over the bonds from left to right and rotate the inner indices of each pair of neighboring sites without changing $\rho$, in the following steps.
First, for the bond between sites $i$ and $i+1$, the merged tensor is regarded as a pure state of the pair of inner indices $(a_i, a_{i+1})$ and the remaining indices.
The reduced state of the inner pair has a rank $m \leq \min(\kappa^2, 4\chi^2)$, and its eigenbasis follows from an SVD.
Second, we number the eigenvectors by $k = 0, 1, \ldots$ in the order of decreasing eigenvalue and apply the unitary on the inner pair that maps the eigenvector $k$ to the basis state $\ket{0}_{a_i} \ket{k}_{a_{i+1}}$ for $k < \kappa$, and the other eigenvectors to the remaining basis states.
When $m \leq \kappa$, the inner index of site $i$ is then left in $\ket{0}$, and the whole content of the pair sits in $a_{i+1}$.
If the earlier steps of the sweep have emptied the inner indices to the left of site $i$ in the same way, the bond then separates the physical indices of the sites up to $i$ from the rest of the purification.
Its Schmidt spectrum is thus the spectrum of the reduced density matrix of these sites, which depends on $\rho$ alone and no longer on the content of the inner indices.
Exchanging the roles of $a_i$ and $a_{i+1}$ in this map moves the content into $a_i$ instead.
Third, we try both unitaries: for each of them, the merged tensor is split again by an SVD without the taper.
The split with the smaller R\'enyi-2 entropy of the Schmidt spectrum at the bond is kept if this entropy is lower than before the rotation and if the split discards a relative weight of at most $10^{-6}$ beyond $\chi$.
Otherwise, the bond is left as it is.
Throughout, the orthogonality center is on the two sites of the bond, and the sweep is applied after the truncation of the inner indices back to $\kappa$ in the encoding.
When all sites have been fully reset, the physical state is a product state, and the inner indices hold only the discarded content, which is not entangled with the physical state.
Once the inner indices to the left of site $i$ are empty, the inner pair is connected to the rest of this content only through the bond index to its right, so $m \leq \chi \leq \kappa$ at each bond of the sweep.
One sweep then gives a purification that is the product of the physical state and the discarded content.
The rotation serves the same purpose as the disentangler of ref.~\cite{Hauschild:2018zjx}, which minimizes the entanglement of a purification by an iterative optimization of a unitary on the inner indices.

Table~\ref{tab:purification} shows the effect at $N_{\mathrm{q}} = 8$.
With all sites as input sites and a full reset, the full QRC has no memory of earlier inputs:
two input histories that end with the same input give the same features to $10^{-15}$.
The purification sweep makes the TNRC with $\chi = 4$ reproduce the features of the full QRC to $3 \times 10^{-5}$,
while without it the content of the inner indices gives the features a dependence on earlier inputs that the full QRC does not have, and an error of 0.1.
At $\chi = 2$, the sweep lowers the error from 0.13 to 0.013.
We attribute the remaining error to the truncations during the evolution between two inputs.
With every second site as an input site and no reset of the other sites, which is the layout of the memory sites of sec.~\ref{sec:lorenz} with $\gamma = 0$, the discarded content is entangled with the sites that are not reset.
The inner pair is then connected to the rest through the physical indices of its two sites as well, so $m$ can exceed $\kappa$, and the sweep removes only part of the content: it lowers the error only from 0.278 to 0.246 at $\chi = 2$ and from 0.161 to 0.138 at $\chi = 4$.

\begin{table}[t]
  \caption{
    Purification sweep after the encoding at $N_{\mathrm{q}} = 8$ ($\kappa = 2\chi$, $p = 1.5$, full reset of the input sites).
    Root-mean-square difference between the features of the TNRC and those of the full QRC over 300 inputs, the first 50 discarded, without and with the purification sweep.
    With all 8 input sites, the inputs are the $Q = 8$ selected inputs of the target $x_0$ of the Lorenz system of sec.~\ref{sec:lorenz}, with $\tau = 1/J$ and $V = 21$; with the input sites 0, 2, 4, 6, they are the first four of them, with the same $\tau$ and $V$, and the other sites are not reset.
  }
  \label{tab:purification}
  \begin{tabular}{llcc}
    \hline\hline
    Input sites & Sweep & $\chi = 2$ & $\chi = 4$ \\
    \hline
    all 8      & no  & 0.127 & 0.097 \\
    all 8      & yes & 0.013 & $3 \times 10^{-5}$ \\
    0, 2, 4, 6 & no  & 0.278 & 0.161 \\
    0, 2, 4, 6 & yes & 0.246 & 0.138 \\
    \hline\hline
  \end{tabular}
\end{table}

\section{Tables of the single-input benchmarks}
\label{sec:tables}

Table~\ref{tab:esp} lists the outcome of the echo-state test for the tapered truncation at $p = 1.5$, for the hard truncation, and for the full QRC.
The floors of $2 \times 10^{-5}$--$2 \times 10^{-4}$ of the spread of the features are set by the single-precision arithmetic of the TNRC, and those of $7 \times 10^{-15}$--$1.4 \times 10^{-13}$ by the double-precision arithmetic of the full QRC.
For the multistable mean-field reservoirs, the pair of copies that stays farther apart reaches, over the last 50 inputs, a largest distance of 1.0--2.4 times the spread.
Table~\ref{tab:esp} lists a different statistic, the median distance of the first pair over the same inputs.
In the multistable mean-field reservoirs, the perturbed copy does not separate from its twin.
For the exponents $p = 1$, 2, and 3 of fig.~\ref{fig:esp}(b), the perturbation grows by a factor of 70--870 at the chaotic $(\chi, N_{\mathrm{q}})$.
At the multistable one, which is $p = 1$ with $N_{\mathrm{q}} = 32$ and $\chi = 2$, the two pairs of copies are still up to 0.47 and 0.23 of the spread apart over the last 50 inputs.

\begin{table}[t]
  \caption{
    Echo-state test for the TNRC with the tapered truncation at $p = 1.5$ and with the hard truncation, and for the full QRC.
    The columns give the classification, the forgetting time $\tau_{\mathrm{f}}$ in inputs,
    the floor of the distance between the copies relative to the spread of the features, and the growth factor of the perturbation of one input, the largest distance from the unperturbed twin divided by the distance at the perturbed input.
    The floor is the median over the last 50 inputs for the first pair, which for multistable and chaotic rows is the residual distance.
    Dashes mark the forgetting times of the multistable and chaotic reservoirs, whose copies do not converge.
  }
  \label{tab:esp}
  \begin{tabular}{rrlrcr}
    \hline\hline
    Reservoir & $N_{\mathrm{q}}$ & Class & $\tau_{\mathrm{f}}$ & Floor & Growth \\
    \hline
    $\chi = 1$ & 4 & echo-state & 5.8 & $2.4 \times 10^{-5}$ & 1.0 \\
    $\chi = 1$ & 6 & echo-state & 7.3 & $2.8 \times 10^{-5}$ & 1.0 \\
    $\chi = 1$ & 8 & echo-state & 27.0 & $4.6 \times 10^{-5}$ & 1.0 \\
    $\chi = 1$ & 16 & multistable & -- & 0.93 & 1.0 \\
    $\chi = 1$ & 32 & multistable & -- & 1.3 & 1.0 \\
    $\chi = 1$ & 64 & multistable & -- & 0.59 & 1.0 \\
    \hline
    $\chi = 2$ & 4 & echo-state & 3.2 & $1.9 \times 10^{-5}$ & 1.0 \\
    $\chi = 2$ & 6 & echo-state & 3.8 & $2.1 \times 10^{-5}$ & 1.0 \\
    $\chi = 2$ & 8 & echo-state & 8.8 & $2.5 \times 10^{-5}$ & 1.0 \\
    $\chi = 2$ & 16 & echo-state & 8.3 & $4.9 \times 10^{-5}$ & 1.0 \\
    $\chi = 2$ & 32 & echo-state & 13.9 & $8.8 \times 10^{-5}$ & 1.0 \\
    $\chi = 2$ & 64 & echo-state & 31.9 & $1.9 \times 10^{-4}$ & 1.0 \\
    \hline
    $\chi = 4$ & 4 & echo-state & 6.3 & $1.7 \times 10^{-5}$ & 1.0 \\
    $\chi = 4$ & 6 & echo-state & 11.2 & $2.7 \times 10^{-5}$ & 1.0 \\
    $\chi = 4$ & 8 & echo-state & 14.9 & $2.7 \times 10^{-5}$ & 1.0 \\
    $\chi = 4$ & 16 & echo-state & 26.3 & $4.9 \times 10^{-5}$ & 1.0 \\
    $\chi = 4$ & 32 & echo-state & 23.7 & $7.1 \times 10^{-5}$ & 1.0 \\
    $\chi = 4$ & 64 & echo-state & 25.7 & $1.2 \times 10^{-4}$ & 1.0 \\
    \hline
    $\chi = 8$ & 4 & echo-state & 13.6 & $2.9 \times 10^{-5}$ & 1.0 \\
    $\chi = 8$ & 8 & echo-state & 15.0 & $3.1 \times 10^{-5}$ & 1.0 \\
    $\chi = 8$ & 16 & echo-state & 20.0 & $6.0 \times 10^{-5}$ & 1.0 \\
    \hline
    $\chi = 2$, hard & 4 & chaotic & -- & 0.85 & 750.5 \\
    $\chi = 2$, hard & 8 & chaotic & -- & 0.74 & 653.9 \\
    $\chi = 2$, hard & 32 & chaotic & -- & 0.67 & 683.8 \\
    \hline
    $\chi = 4$, hard & 4 & chaotic & -- & 0.57 & 500.7 \\
    $\chi = 4$, hard & 8 & chaotic & -- & 0.39 & 400.2 \\
    $\chi = 4$, hard & 32 & chaotic & -- & 0.63 & 535.6 \\
    \hline
    full & 4 & echo-state & 13.5 & $7.3 \times 10^{-15}$ & 1.0 \\
    full & 6 & echo-state & 12.6 & $1.3 \times 10^{-13}$ & 1.0 \\
    full & 8 & echo-state & 23.7 & $1.4 \times 10^{-13}$ & 1.0 \\
    \hline\hline
  \end{tabular}
\end{table}

Tables~\ref{tab:capacity} and~\ref{tab:diagnostics} list the capacities, the NARMA errors, and the state diagnostics of the reservoirs of sec.~\ref{sec:results}.
The ridge parameter chosen by the held-out procedure lies between $10^{-7}$ and $10^{-3}$, with two exceptions at the edges of the grid.
For the full QRC at $N_{\mathrm{q}} = 6$, it is $10^{-16}$--$10^{-15}$, so the readout is effectively unregularized,
and for all reservoirs at $N_{\mathrm{q}} = 2$, whose capacities are all below 3, it sits at the upper edge, 10, for three or four of the held-out sequences.

Table~\ref{tab:diagnostics} also lists the order-statistics (ORS) diagnostic $G_{\mathrm{ORS}}$ of ref.~\cite{Domingo:2026ewg}, an expressivity score that compares the four largest computational-basis probabilities of a state with their distribution for Haar-random pure states.
With $p_{(k)}$ the $k$-th largest of these probabilities and $P_k$ its probability density for Haar-random pure states, it is
\begin{align}
  G_{\mathrm{ORS}} = \left\langle \sum_{k=1}^{4} \frac{1}{k} \log P_k(p_{(k)}) \right\rangle - \left\langle \sum_{k=1}^{4} \frac{1}{k} \log P_k(p_{(k)}) \right\rangle_{\mathrm{Haar}},
\end{align}
where the first average runs over the states of the reservoir at the probe times and the second over Haar-random pure states.
It vanishes on average for Haar-random states, and large negative values mark states whose largest probabilities are unlikely for a random state.
For the TNRC, we find these probabilities by a beam search over bit strings that keeps 256 candidates, which is exact for $N_{\mathrm{q}} \leq 8$.
Domingo \textit{et al.}~\cite{Domingo:2026ewg} evaluate $G_{\mathrm{ORS}}$ on the output states of an ensemble of random reservoir unitaries and, for noisy outputs, correct the Haar reference for depolarizing noise.
We instead evaluate it on the states of one reservoir at the probe times without this correction, so that for the strongly mixed states of the full QRC it also reflects their mixedness.
Beyond $N_{\mathrm{q}} = 8$, it reaches $-10^{3}$ to $-4 \times 10^{10}$ for the TNRC.
For states this far from random ones, it is close to $-2^{N_{\mathrm{q}}}$ times the sum of the four largest probabilities, so its scale grows with the dimension of the Hilbert space, and we do not interpret it there.

\begin{table*}[t]
  \caption{
    Capacities and NARMA errors of the single-input reservoirs at the operating point of table~\ref{tab:operating_point}, averaged over the four held-out input sequences.
    The columns give the number of virtual nodes $V$, the MC, the IPC, and the $C^{(d)}$ of sec.~\ref{sec:benchmarks} after subtraction of the null floor, the NRMSE of NARMA-$n$, and the outcome of the echo-state test.
    For the ESN, the smallest and largest values of each column over its four graphs are given.
    Dashes mark values that were not computed or do not apply.
  }
  \label{tab:capacity}
  \setlength{\tabcolsep}{5pt}
  \begin{tabular}{lrrrrrrrrrrl}
    \hline\hline
    Reservoir & $N_{\mathrm{q}}$ & $V$ & MC & IPC & $C^{(1)}$ & $C^{(2)}$ & $C^{(3)}$ & NARMA-2 & NARMA-5 & NARMA-10 & Echo-state test \\
    \hline
    $\chi = 1$ & 2 & 210 & 0.4 & 0.5 & 0.4 & 0.1 & 0.0 & 0.894 & 0.934 & 0.957 & -- \\
    $\chi = 1$ & 4 & 63 & 2.1 & 7.4 & 2.1 & 2.7 & 2.6 & 0.830 & 0.814 & 0.906 & echo-state \\
    $\chi = 1$ & 6 & 31 & 3.3 & 13.1 & 3.3 & 4.6 & 5.3 & 0.582 & 0.775 & 0.866 & echo-state \\
    $\chi = 1$ & 8 & 21 & 3.6 & 16.0 & 3.6 & 5.7 & 6.8 & 0.512 & 0.672 & 0.852 & echo-state \\
    $\chi = 1$ & 16 & 9 & 6.0 & 20.4 & 6.0 & 7.3 & 7.1 & 0.482 & 0.628 & 0.758 & multistable \\
    $\chi = 1$ & 32 & 4 & 9.4 & 25.1 & 9.3 & 8.6 & 7.2 & 0.574 & 0.626 & 0.743 & multistable \\
    $\chi = 1$ & 64 & 2 & 9.5 & 21.9 & 8.8 & 7.6 & 5.6 & 0.700 & 0.716 & 0.815 & multistable \\
    \hline
    $\chi = 2$ & 2 & 210 & 2.1 & 2.7 & 2.1 & 0.7 & 0.0 & 0.822 & 0.879 & 0.927 & -- \\
    $\chi = 2$ & 4 & 63 & 3.5 & 16.8 & 3.5 & 6.1 & 7.2 & 0.245 & 0.739 & 0.855 & echo-state \\
    $\chi = 2$ & 6 & 31 & 5.2 & 31.4 & 5.2 & 11.9 & 14.3 & 0.153 & 0.613 & 0.824 & echo-state \\
    $\chi = 2$ & 8 & 21 & 5.5 & 35.6 & 5.5 & 13.1 & 17.0 & 0.144 & 0.511 & 0.832 & echo-state \\
    $\chi = 2$ & 16 & 9 & 9.9 & 75.9 & 9.9 & 31.9 & 34.1 & 0.085 & 0.235 & 0.721 & echo-state \\
    $\chi = 2$ & 32 & 4 & 18.9 & 130.6 & 18.8 & 65.7 & 46.1 & 0.111 & 0.257 & 0.464 & echo-state \\
    $\chi = 2$ & 64 & 2 & 35.6 & 157.7 & 27.2 & 100.7 & 29.7 & 0.154 & 0.331 & 0.434 & echo-state \\
    \hline
    $\chi = 4$ & 2 & 210 & 2.1 & 2.7 & 2.1 & 0.7 & 0.0 & 0.822 & 0.879 & 0.927 & -- \\
    $\chi = 4$ & 4 & 63 & 6.4 & 36.9 & 6.4 & 15.5 & 14.9 & 0.124 & 0.422 & 0.819 & echo-state \\
    $\chi = 4$ & 6 & 31 & 7.1 & 50.2 & 7.1 & 19.3 & 23.8 & 0.075 & 0.380 & 0.795 & echo-state \\
    $\chi = 4$ & 8 & 21 & 9.2 & 71.6 & 9.2 & 28.6 & 33.7 & 0.113 & 0.364 & 0.759 & echo-state \\
    $\chi = 4$ & 16 & 9 & 16.8 & 138.7 & 16.8 & 63.1 & 58.8 & 0.069 & 0.138 & 0.456 & echo-state \\
    $\chi = 4$ & 32 & 4 & 28.1 & 210.2 & 26.1 & 118.1 & 66.0 & 0.077 & 0.184 & 0.293 & echo-state \\
    $\chi = 4$ & 64 & 2 & 47.4 & 236.2 & 30.8 & 172.5 & 32.8 & 0.091 & 0.250 & 0.406 & echo-state \\
    \hline
    $\chi = 8$ & 4 & 63 & 8.9 & 46.7 & 8.9 & 22.1 & 15.7 & 0.079 & 0.260 & 0.593 & echo-state \\
    $\chi = 8$ & 8 & 21 & 11.8 & 109.2 & 11.8 & 43.2 & 54.2 & 0.062 & 0.242 & 0.695 & echo-state \\
    $\chi = 8$ & 16 & 9 & 21.2 & 192.5 & 20.8 & 96.9 & 74.8 & 0.062 & 0.135 & 0.425 & echo-state \\
    \hline
    full & 2 & 210 & 2.1 & 2.7 & 2.1 & 0.7 & 0.0 & 0.822 & 0.879 & 0.927 & -- \\
    full & 4 & 63 & 8.9 & 46.7 & 8.9 & 22.1 & 15.7 & 0.079 & 0.260 & 0.593 & echo-state \\
    full & 6 & 31 & 14.9 & 187.5 & 14.9 & 69.4 & 103.3 & 0.052 & 0.071 & 0.271 & echo-state \\
    full & 8 & 21 & 17.4 & 214.0 & 17.4 & 82.5 & 114.1 & 0.055 & 0.087 & 0.259 & echo-state \\
    \hline
    ESN, min. & -- & -- & 27.2 & 320.5 & 27.2 & 156.4 & 136.6 & 0.010 & 0.022 & 0.191 & -- \\
    ESN, max. & -- & -- & 28.5 & 338.5 & 28.1 & 165.5 & 146.8 & 0.013 & 0.026 & 0.211 & -- \\
    \hline\hline
  \end{tabular}
\end{table*}

\begin{table*}[t]
  \caption{
    State diagnostics of the single-input reservoirs, averaged, except for the connected correlation, over 64 probe times in each of four input sequences.
    The columns give the R\'enyi-2 entropy $S_2(\rho)$, the R\'enyi-2 analog $I_2$ of the mutual information averaged over the bonds, the largest time-averaged block entropy $S(\rho_R)$ over the bonds,
    the time-averaged largest eigenvalue of $\rho_R$ minimized over the bonds,
    the connected correlation $\abs{\expval{Z_i Z_{i+1}} - \expval{Z_i}\expval{Z_{i+1}}}$ averaged over the sites and over all inputs after the washout,
    and the order-statistics diagnostic $G_{\mathrm{ORS}}$~\cite{Domingo:2026ewg}.
    Entropies are in nats.
    The mean-field reservoir ($S_2 = I_2 = S(\rho_R) = 0$) and $N_{\mathrm{q}} = 2$ are not listed, and dashes mark values that were not computed or are not interpreted.
  }
  \label{tab:diagnostics}
  \begin{tabular}{lrcccccr}
    \hline\hline
    Reservoir & $N_{\mathrm{q}}$ & $S_2(\rho)$ & $I_2$ & $\max S(\rho_R)$ & $\min \lambda_{\max}(\rho_R)$ & Connected $ZZ$ & $G_{\mathrm{ORS}}$ \\
    \hline
    $\chi = 2$ & 4 & 0.0017 & 0.084 & 0.115 & 0.973 & 0.080 & $-1.79$ \\
    $\chi = 2$ & 6 & 0.0031 & 0.042 & 0.103 & 0.977 & 0.073 & $-8.45$ \\
    $\chi = 2$ & 8 & 0.0016 & 0.020 & 0.076 & 0.984 & 0.064 & $-34.26$ \\
    $\chi = 2$ & 16 & 0.0027 & 0.015 & 0.089 & 0.981 & 0.053 & -- \\
    $\chi = 2$ & 32 & 0.0026 & 0.010 & 0.089 & 0.981 & 0.050 & -- \\
    $\chi = 2$ & 64 & 0.0025 & 0.007 & 0.089 & 0.981 & 0.047 & -- \\
    \hline
    $\chi = 4$ & 4 & 0.0356 & 0.169 & 0.242 & 0.943 & 0.091 & $-1.72$ \\
    $\chi = 4$ & 6 & 0.0120 & 0.099 & 0.163 & 0.964 & 0.080 & $-8.83$ \\
    $\chi = 4$ & 8 & 0.0082 & 0.046 & 0.111 & 0.977 & 0.068 & $-34.12$ \\
    $\chi = 4$ & 16 & 0.0152 & 0.037 & 0.156 & 0.966 & 0.061 & -- \\
    $\chi = 4$ & 32 & 0.0180 & 0.031 & 0.169 & 0.962 & 0.058 & -- \\
    $\chi = 4$ & 64 & 0.0129 & 0.017 & 0.126 & 0.974 & 0.047 & -- \\
    \hline
    $\chi = 8$ & 4 & 0.8832 & 0.441 & 1.282 & 0.616 & 0.081 & 0.41 \\
    $\chi = 8$ & 8 & 0.0446 & 0.089 & 0.223 & 0.953 & 0.068 & $-34.07$ \\
    $\chi = 8$ & 16 & 0.0734 & 0.076 & 0.316 & 0.927 & 0.062 & -- \\
    \hline
    full & 4 & 0.8826 & 0.441 & 1.281 & -- & 0.081 & 0.40 \\
    full & 6 & 2.2618 & 0.607 & 2.710 & -- & 0.037 & 0.05 \\
    full & 8 & 2.7492 & 0.665 & 3.663 & -- & 0.030 & $-1.95$ \\
    \hline\hline
  \end{tabular}
\end{table*}

\section{Settings and tables of the forecasting benchmarks}
\label{sec:sticm_tables}

This appendix gives the settings that sec.~\ref{sec:sticm} leaves out, followed by tables~\ref{tab:lorenz},~\ref{tab:xonly}, and~\ref{tab:metrla} of its results.
The settings follow the order of the computation: the data, the inputs, the encoders, the linear readout, TCN-STICM with the neural-network readout, the classical references, and the statistics, followed by the echo-state check, the fits of fig.~\ref{fig:xonly}(b), and a note on the ridge parameters.

The Lorenz system follows Supplementary Note 6 of ref.~\cite{chen2020autoreservoir} and Supplementary Section 5 of ref.~\cite{Peng:2024sticm}.
It is integrated by the Euler method with the step $0.02$ for 10,000 steps after 2000 transient steps, and each Euler step is one time step $t$ of the data.
The training windows start at each time step and lie before $t = 6950$, and the first predicted times of 1024 evaluation windows are equally spaced between $t = 7000$ and $9984$.

For METR-LA, the target is detector 717816.
The training windows lie in the first 95 days, and 1024 evaluation windows predict from equally spaced times in the remaining 24 days.
The data have 5-minute intervals, and zero readings are outages.
We replace them by the last observation of the detector before averaging over the 10-minute bins, and we mark each bin that contains an outage.
The marked bins of the target are left out of the fits, and evaluation windows whose future values contain one are dropped.
The selection of the windows by the standard deviation of their future speeds leaves 4191 training windows.
Of the 1024 evaluation windows, 803 have no outage in their future target values, and 318 of these pass the selection.

The selected inputs of a target are the $Q$ variables, the target included, that are best reconstructed from delay vectors of the target on the training period.
The delay vector at a time holds the values of the target at this time and at the nine steps before it.
We measure the quality of the reconstruction by the cross-map skill of convergent cross mapping (CCM)~\cite{Sugihara:2012ccm}, the correlation between a variable and its estimate from the times at which the delay vector of the target is closest to the current one.
We use this skill only to rank the variables and do not test its convergence with the length of the data, on which CCM bases its criterion of causality.
The original STICM selects its inputs by Granger causality instead~\cite{Peng:2024sticm}.
In all settings, each input variable is centered by its median and divided by its interquartile range over the training period.
For METR-LA, this scaling is applied to the residuals over the climatology.

The features of the TNRC and the full QRC encoders are taken at $V = \lfloor 630 / n_{\mathrm{obs}} \rfloor$ virtual nodes, where $n_{\mathrm{obs}}$ is the number of observables.
This gives $V = 21$ and 630 features at $Q = 8$, $V = 4$ and 600 features at $Q = 32$, and $V = 4$ and 560 features with partial observation.
The longer chains of the spaced inputs and the memory sites have $V = 2$ at 60 sites and $V = 1$ at 120 sites.
The number of Trotter steps per input is the smallest multiple of $V$ not below 10.
Since $V$ and the Trotter step change with $Q$, we treat $Q = 8$ and 32 as two settings rather than as a scan in $Q$.
With partial observation, we leave out $\varepsilon = 0.5$ at $\chi = 2$ and add two encoders, one with $\chi = 8$ at $\varepsilon = 0.2$ and one with $\varepsilon = 0.1$ at $\chi = 4$.

The linear readout standardizes the features over the training period.
Its ridge parameter is chosen from $\{10^{-12}, 10^{-11}, \ldots, 10^{6}\}$ by the mean squared error of the forecast on the validation windows, the last 20\% of the training windows, with the regressions fitted on the earlier windows that do not overlap them.
The regressions are then refitted on all training windows.

The encoder of TCN-STICM has four causal convolutional layers with 128, 64, 32, and $L$ channels, the kernel size 3, and the dilations 1, 2, 4, and 8, and its decoder mirrors it.
For the Lorenz system, ref.~\cite{Peng:2024sticm} uses a larger encoder of six layers.
The loss is the sum of a supervision term for the known values, a consistency term, which penalizes the spread of the entries that refer to the same time, and the reconstruction error of the decoder, with the weights 3, 3, and 1 that ref.~\cite{Peng:2024sticm} uses for the Lorenz system.
Unlike in ref.~\cite{Peng:2024sticm}, the consistency term runs over the known times as well as the future ones, and the three terms are normalized differently.
TCN-STICM is trained with eight random seeds by Adam~\cite{Kingma:2014vow} without weight decay, with the learning rate $10^{-3}$ and minibatches of 4 windows for the Lorenz system and 16 for METR-LA.
It keeps the parameters with the smallest error on the validation windows and stops after 16,384 steps or after 4096 steps without improvement.
The neural-network readout of sec.~\ref{sec:lorenz}, whose hidden layer has 128 units, is trained in the same way.
For the Lorenz system with selected inputs, about 70\% of the training runs of TCN-STICM and of the neural-network readout reach the limit of 16,384 steps, so their results are those of a fixed training budget.
Note that the linear readout is refitted on all training windows, while TCN-STICM is never trained on the validation windows.

The classical references are specified as follows, and their settings are chosen by the validation error of the linear readout, averaged over the targets.
Each unit of site $i$ of the local random features outputs $\tanh(\bm{w} \cdot \bm{z}_i + b)$ with its own random $\bm{w}$ and $b$,
where $\bm{z}_i$ holds the inputs of the sites within $\lfloor B/2 \rfloor$ of site $i$ for a band of $B$ sites, at the delays 0, $a$, $2a$, and $3a$ for delayed inputs.
The entries of $\bm{w}$ are drawn from the normal distribution with the standard deviation $g / \sqrt{\dim \bm{z}_i}$, where $g$ is an input scale, and $b$ uniformly from $[-1, 1]$.
There are $\lfloor 630/Q \rfloor$ units per site, where $Q$ is the number of inputs.
We scan $B \in \{1, 3, 5\}$ and $g \in \{0.3, 1, 3\}$, which gives $B = 3$ and $g = 3$ for selected inputs at both $Q$, and $B = 1$ and $g = 3$ for partial observation.
For delayed inputs, which we use with partial observation only, we scan $B \in \{1, 3\}$, $a \in \{1, 2, 4\}$, and $g \in \{0.3, 1\}$, which gives $B = 1$, $a = 1$, and $g = 1$.
The delay polynomial, also for partial observation only, uses the monomials up to degree 2 or 3 in $x_j(t)$, $x_j(t - a)$, $x_j(t - 2a)$, and $x_j(t - 3a)$.
We scan $a \in \{1, 2, 3, 4\}$ and the two degrees, which gives $a = 1$ and the degree 3.
The iterated quadratic model, a further reference for selected inputs, fits the change of all inputs over one step by a ridge regression on the inputs and their pairwise products, with the ridge parameter chosen on the validation windows, and iterates this map from the last known inputs over the $L - 1$ future steps.

For each target and each training seed or random draw, we take the median over the windows before averaging.
The bootstrap draws blocks of 40 consecutive evaluation windows for the Lorenz system, and of 32 for METR-LA, with replacement until the size of the evaluation set is reached, and recomputes this statistic on the drawn windows.
We repeat this 2000 times and take the central 95\% of the recomputed values as the interval.
We compute all differences before rounding, so they can deviate by one unit in the last digit from the differences of the rounded values in the text and the tables.

The echo-state check with partial observation drives two copies of an encoder with two prefixes of 60 inputs that start at $t = 6000$ and 3000, and then with the same 300 inputs from $t = 100$.
It records the root-mean-square distance between the features of the two copies relative to the spread of the features of the first copy.
An encoder passes the check if this distance falls to $10^{-4}$ or below within the 300 common inputs.
Unlike the echo-state test of sec.~\ref{sec:benchmarks}, the check uses a single pair of copies and no perturbed copy, so it does not test for chaos separately.
For the encoders with memory sites, we tested the reset weights $\gamma = 0.1$, 0.2, and 0.3 in addition to $\gamma = 0$.
Table~\ref{tab:xonly} lists the memory sites with $\gamma = 0$ and 0.1 only at $\chi = 1$, the one bond dimension at which the encoders pass the check with both weights.
With $\gamma = 0.2$, the weight used in sec.~\ref{sec:lorenz}, a longer run with 600 common inputs gives a median of the distance over the last 200 inputs of at most $1.4 \times 10^{-5}$.
The encoder with $\chi = 8$ and $\varepsilon = 0.2$ passes the check but converges less cleanly: after the distance first falls to $10^{-4}$ or below, it exceeds $10^{-4}$ again on 28 of the remaining inputs, compared to 2 at $\chi = 4$.

For the fits of the random inputs of fig.~\ref{fig:xonly}(b), the regression is fitted on the first half of the steps after a washout and scored on the second half, and we quote the largest $R^2$ of three ridge parameters.

The ridge parameter of the linear readout reaches the lower edge $10^{-12}$ of its grid for some readouts of the Lorenz system.
With selected inputs, these are readouts of the TNRC, full QRC, and ESN-STICM encoders and of the local random features.
For most of them, the validation error does not change for ridge parameters below $10^{-7}$, and the readout is effectively unregularized.
The exceptions are three readouts of the target $x_0$ at $Q = 8$, those of the TNRC with $\chi = 1$ at $\varepsilon = 1$ and 0.5 and of one order of the shuffled TNRC, for which the validation error still decreases toward the edge, so they may be slightly suboptimal.
With partial observation, the edge is reached for three readouts of the TNRC encoders, for which the validation error likewise does not change below $10^{-7}$, and for most readouts of the raw inputs and of the delay polynomial.
For the delay polynomial, the validation error still decreases toward it for 24 of the 30 targets, so this classical reference may be suboptimal, which can only favor the TNRC in the comparison.
For METR-LA, no readout of the TNRC, full QRC, or ESN-STICM encoders reaches the edge.

\begin{table*}[t]
  \caption{
    Coupled Lorenz-63 system with selected inputs: median window PCC and RMSE (in units of $x_j$), averaged over the three targets and the replicas.
    All encoders use the linear readout, whereas the iterated quadratic model and TCN-STICM forecast directly.
    The replicas are the eight training seeds for TCN-STICM, the three random draws for the local random features, the four chain orders for the shuffled TNRC, and the four graphs for ESN-STICM.
    The number in parentheses is the larger half-width of the 95\% moving-block bootstrap interval of the PCC in units of the last digit; these intervals are not paired, so they do not serve to compare rows.
    Dashes mark settings that were not run and entries that do not apply.
  }
  \label{tab:lorenz}
  \begin{tabular}{lcccc}
    \hline\hline
    & \multicolumn{2}{c}{$Q = 8$} & \multicolumn{2}{c}{$Q = 32$} \\
    Encoder & PCC & RMSE & PCC & RMSE \\
    \hline
    TNRC $\chi=1$, $\varepsilon=1$ & 0.992(1) & 0.61 & 0.945(9) & 1.89 \\
    TNRC $\chi=2$, $\varepsilon=1$ & 0.988(2) & 0.71 & 0.962(5) & 1.61 \\
    TNRC $\chi=4$, $\varepsilon=1$ & 0.987(2) & 0.77 & 0.964(4) & 1.60 \\
    TNRC $\chi=1$, $\varepsilon=0.5$ & 0.984(2) & 0.92 & 0.936(9) & 1.96 \\
    TNRC $\chi=2$, $\varepsilon=0.5$ & 0.960(5) & 1.57 & 0.873(20) & 3.02 \\
    TNRC $\chi=4$, $\varepsilon=0.5$ & 0.967(4) & 1.34 & 0.921(11) & 2.18 \\
    TNRC $\chi=1$, $\varepsilon=0.2$ & 0.962(6) & 1.56 & 0.870(23) & 2.97 \\
    TNRC $\chi=2$, $\varepsilon=0.2$ & 0.928(9) & 1.91 & 0.884(14) & 2.60 \\
    TNRC $\chi=4$, $\varepsilon=0.2$ & 0.965(5) & 1.29 & 0.921(9) & 2.02 \\
    full QRC $\varepsilon=1$ & 0.987(2) & 0.76 & -- & -- \\
    full QRC $\varepsilon=0.5$ & 0.987(2) & 0.76 & -- & -- \\
    full QRC $\varepsilon=0.2$ & 0.979(3) & 0.96 & -- & -- \\
    TNRC $\chi=4$, $\varepsilon=1$, shuffled & 0.962(5) & 1.28 & 0.723(35) & 3.87 \\
    ESN-STICM & 0.932(9) & 1.77 & 0.604(53) & 5.12 \\
    raw inputs & 0.677(44) & 4.91 & 0.646(65) & 4.92 \\
    local random features, band 3 & 0.999(1) & 0.16 & 0.980(2) & 0.96 \\
    iterated quadratic model & 1.000(1) & 0.06 & 1.000(1) & 0.08 \\
    TCN-STICM & 0.997(1) & 0.32 & 0.964(4) & 1.73 \\
    \hline\hline
  \end{tabular}
\end{table*}

\begin{table*}[t]
  \caption{
    Partial observation of the coupled Lorenz-63 system: median window PCC and RMSE (in units of $x_j$) of the linear readout, averaged over the 30 targets.
    For the local random features, with and without delayed inputs, the values are averaged over three random draws of the chosen setting, and ESN-STICM uses one graph.
    The number in parentheses is the larger half-width of the 95\% moving-block bootstrap interval of the PCC in units of the last digit; these intervals are not paired, so they do not serve to compare rows.
    Spaced inputs are fed to every second or fourth site of a chain of 60 or 120 sites, and the sites between them are fully reset after each input.
    Memory sites, on every second site, are reset with the weight $\gamma$ instead.
  }
  \label{tab:xonly}
  \begin{tabular}{lcc}
    \hline\hline
    Encoder & PCC & RMSE \\
    \hline
    raw inputs & 0.622(40) & 6.44 \\
    local random features, band 1 & 0.906(6) & 3.47 \\
    local random features of delayed inputs & 0.921(4) & 1.99 \\
    delay polynomial of $x_j$ & 0.970(1) & 0.98 \\
    ESN-STICM & 0.578(40) & 6.53 \\
    \hline
    TNRC $\chi=1$, $\varepsilon=1$ & 0.405(39) & 6.39 \\
    TNRC $\chi=2$, $\varepsilon=1$ & 0.419(41) & 6.44 \\
    TNRC $\chi=4$, $\varepsilon=1$ & 0.415(43) & 6.44 \\
    TNRC $\chi=1$, $\varepsilon=0.5$ & 0.336(38) & 6.60 \\
    TNRC $\chi=4$, $\varepsilon=0.5$ & 0.465(42) & 6.14 \\
    TNRC $\chi=1$, $\varepsilon=0.2$ & 0.384(39) & 6.57 \\
    TNRC $\chi=2$, $\varepsilon=0.2$ & 0.553(35) & 5.54 \\
    TNRC $\chi=4$, $\varepsilon=0.2$ & 0.697(25) & 4.89 \\
    TNRC $\chi=8$, $\varepsilon=0.2$ & 0.564(31) & 5.38 \\
    TNRC $\chi=4$, $\varepsilon=0.1$ & 0.683(20) & 4.79 \\
    \hline
    spaced inputs, every second site, $\chi=1$ & 0.685(20) & 4.78 \\
    spaced inputs, every second site, $\chi=2$ & 0.539(34) & 5.58 \\
    spaced inputs, every second site, $\chi=4$ & 0.397(38) & 6.28 \\
    spaced inputs, every fourth site, $\chi=1$ & 0.739(18) & 4.22 \\
    memory sites, $\gamma=0$, $\chi=1$ & 0.501(34) & 5.63 \\
    memory sites, $\gamma=0.1$, $\chi=1$ & 0.559(29) & 5.43 \\
    memory sites, $\gamma=0.2$, $\chi=1$ & 0.584(27) & 5.26 \\
    memory sites, $\gamma=0.2$, $\chi=2$ & 0.645(28) & 5.34 \\
    memory sites, $\gamma=0.2$, $\chi=4$ & 0.548(37) & 5.66 \\
    \hline\hline
  \end{tabular}
\end{table*}

\begin{table*}[t]
  \caption{
    Forecasting results on METR-LA (detector 717816).
    The columns give the medians over the evaluation windows of the PCC, the PCC of the residuals over the daily climatology (rPCC), and the RMSE in mph,
    averaged over the replicas as in table~\ref{tab:lorenz}.
    All encoders use the linear readout, whereas TCN-STICM forecasts directly and the daily climatology is itself the forecast.
    A superscript $+$ ($-$) marks a PCC, rPCC, or RMSE whose paired 95\% interval of the difference to the raw-input readout lies entirely on the better (worse) side of zero.
    Dashes mark settings that were not run and entries that do not apply.
  }
  \label{tab:metrla}
  \begin{tabular}{lcccccc}
    \hline\hline
    & \multicolumn{3}{c}{$Q = 8$} & \multicolumn{3}{c}{$Q = 32$} \\
    Encoder & PCC & rPCC & RMSE & PCC & rPCC & RMSE \\
    \hline
    daily climatology & 0.842$^{+}$ & -- & 15.2$^{-}$ & 0.842$^{+}$ & -- & 15.2$^{-}$ \\
    raw inputs & 0.789 & 0.23 & 12.5 & 0.798 & 0.12 & 13.2 \\
    TNRC $\chi=1$, $\varepsilon=1$ & 0.745$^{-}$ & 0.22 & 12.7 & 0.814 & 0.27 & 11.9$^{+}$ \\
    TNRC $\chi=2$, $\varepsilon=1$ & 0.746$^{-}$ & 0.17 & 12.6 & 0.808 & 0.26 & 12.3 \\
    TNRC $\chi=4$, $\varepsilon=1$ & 0.762 & 0.19 & 12.6 & 0.804 & 0.26 & 12.5 \\
    TNRC $\chi=1$, $\varepsilon=0.5$ & 0.765 & 0.14 & 12.0 & 0.749 & 0.23 & 12.3 \\
    TNRC $\chi=2$, $\varepsilon=0.5$ & 0.788 & 0.16 & 12.2 & 0.742 & 0.18 & 13.2 \\
    TNRC $\chi=4$, $\varepsilon=0.5$ & 0.758 & 0.20 & 12.4 & 0.760 & 0.21 & 12.7 \\
    TNRC $\chi=1$, $\varepsilon=0.2$ & 0.785 & 0.23 & 12.3 & 0.767 & 0.12 & 12.2$^{+}$ \\
    TNRC $\chi=2$, $\varepsilon=0.2$ & 0.776 & 0.13$^{-}$ & 12.4 & 0.772 & 0.09 & 12.8 \\
    TNRC $\chi=4$, $\varepsilon=0.2$ & 0.752 & 0.13 & 12.3 & 0.788 & 0.14 & 13.4 \\
    full QRC $\varepsilon=1$ & 0.763 & 0.19 & 12.6 & -- & -- & -- \\
    full QRC $\varepsilon=0.5$ & 0.758 & 0.28 & 12.2 & -- & -- & -- \\
    full QRC $\varepsilon=0.2$ & 0.768 & 0.23 & 12.3 & -- & -- & -- \\
    ESN-STICM & 0.788 & 0.28 & 12.0 & 0.767 & 0.12 & 12.8 \\
    TCN-STICM & 0.823 & 0.41$^{+}$ & 11.5$^{+}$ & 0.813 & 0.28 & 12.8 \\
    \hline\hline
  \end{tabular}
\end{table*}

\bibliographystyle{apsrev4-1}
\bibliography{references}

\end{document}